\documentclass[conference]{IEEEtran}
\IEEEoverridecommandlockouts

\PassOptionsToPackage{numbers,sort&compress}{natbib}
\usepackage{natbib}

\usepackage[utf8]{inputenc}
\usepackage[T1]{fontenc}
\usepackage{amsmath,amssymb,amsfonts}
\usepackage{graphicx}
\usepackage{booktabs}
\usepackage{multirow}
\usepackage{xcolor}
\usepackage{url}
\usepackage{xspace}
\usepackage{microtype}
\usepackage[hypcap=true]{caption}
\usepackage{siunitx}
\usepackage{hyperref}
\hypersetup{
  pdftitle={Sorting, Not Calibration: A Price-Blind Comparison of Language Models and Prediction Markets},
  pdfauthor={Adithyan Krishnan, Ritu Rajesh Kanchi, Mukunda NS, Ishaan Bhola},
  pdfkeywords={language models, forecasting, prediction markets, calibration, Brier score, correlated errors},
}

\usepackage{tikz}
\usetikzlibrary{positioning, arrows.meta, calc}
\usepackage{pgfplots}
\pgfplotsset{compat=1.18}
\usepgfplotslibrary{groupplots}
\colorlet{cMarket}{black}
\colorlet{cGptFiveTwo}{blue!75!black}
\colorlet{cGptFiveFive}{blue!55}
\colorlet{cGptOss}{teal!75!black}
\colorlet{cKimiKTwoFive}{violet!75!black}
\colorlet{cKimiKTwoSix}{violet!50}
\colorlet{cDsVThreeTwo}{brown!80!black}
\colorlet{cDsVFourPro}{brown!60}
\colorlet{cGlmFiveOne}{olive!85!black}
\colorlet{cHighlight}{red!80!black}
\colorlet{cMuted}{gray!55}

\pgfplotsset{
  mdl/filled/.style={solid, mark options={solid, fill=.}},
  mdl/open/.style={solid, mark options={solid, fill=white}},
  mdl/market/.style={color=cMarket, mark=star, dashed,
                     mark options={solid}},
  mdl/gpt-5.2/.style={mdl/filled, color=cGptFiveTwo, mark=*},
  mdl/gpt-5.5/.style={mdl/open, color=cGptFiveFive, mark=o},
  mdl/gpt-oss-120b/.style={mdl/filled, color=cGptOss, mark=square*},
  mdl/kimi-k2.5/.style={mdl/filled, color=cKimiKTwoFive, mark=diamond*},
  mdl/kimi-k2.6/.style={mdl/open, color=cKimiKTwoSix, mark=diamond},
  mdl/deepseek-v3.2/.style={mdl/filled, color=cDsVThreeTwo, mark=pentagon*},
  mdl/deepseek-v4-pro/.style={mdl/open, color=cDsVFourPro, mark=pentagon},
  mdl/glm-5.1/.style={mdl/open, color=cGlmFiveOne, mark=triangle},
  highlight/.style={color=cHighlight, line width=1.1pt, mark size=3.2pt},
  muted/.style={color=cMuted},
  paperaxis/.style={
    width=\linewidth,
    height=0.62\linewidth,
    tick label style={font=\footnotesize},
    label style={font=\footnotesize},
    title style={font=\small},
    legend style={font=\footnotesize, draw=gray!50, fill=white,
                  fill opacity=0.9, text opacity=1, rounded corners=1pt},
    every axis plot/.append style={line width=0.7pt},
    grid style={gray!25, line width=0.3pt},
    axis line style={gray!60},
    tick style={gray!60},
  },
  papermark/.style={mark size=2.4pt},
}

\usepackage{placeins}
\usepackage{float}
\usepackage{balance}

\usepackage{titlesec}
\titleformat{\section}
  {\normalfont\large\bfseries}{\thesection}{0.8em}{}
\titleformat{\subsection}
  {\normalfont\normalsize\bfseries}{\thesubsection}{0.8em}{}
\titleformat{\subsubsection}
  {\normalfont\normalsize\bfseries\itshape}{\thesubsubsection}{0.8em}{}
\renewcommand{\thesection}{\arabic{section}}
\renewcommand{\thesubsection}{\arabic{section}.\arabic{subsection}}
\renewcommand{\thesubsubsection}{\arabic{section}.\arabic{subsection}.\arabic{subsubsection}}

\newcommand{\mGptFiveTwo}{GPT-5.2\xspace}          %
\newcommand{\mGptOss}{gpt-oss-120b\xspace}          %
\newcommand{\mKimiKTwoFive}{Kimi K2.5\xspace}       %
\newcommand{\mDeepSeekVThreeTwo}{DeepSeek V3.2\xspace} %
\newcommand{\mGptFiveFive}{GPT-5.5\xspace}          %
\newcommand{\mGlmFiveOne}{GLM-5.1\xspace}           %
\newcommand{\mKimiKTwoSix}{Kimi K2.6\xspace}        %
\newcommand{\mDeepSeekVFourPro}{DeepSeek V4 Pro\xspace} %

\newcommand{\market}{the market\xspace}
\newcommand{\polymarket}{Polymarket\xspace}
\newcommand{\kalshi}{Kalshi\xspace}
\newcommand{\polybench}{PolyBench\xspace}
\newcommand{\winA}{Window~A\xspace}   %
\newcommand{\winB}{Window~B\xspace}   %
\newcommand{\winC}{Window~C\xspace}   %

\newcommand{\code}[1]{\texttt{\hyphenchar\font=`\-\relax #1}}

\title{Sorting, Not Calibration: A Price-Blind Comparison of Language Models and Prediction Markets}
\author{%
\IEEEauthorblockN{Adithyan Krishnan}
\IEEEauthorblockA{SuperAGI Research}
\and
\IEEEauthorblockN{Ritu Rajesh Kanchi}
\IEEEauthorblockA{SuperAGI Research}
\and
\IEEEauthorblockN{Mukunda NS}
\IEEEauthorblockA{SuperAGI Research}
\and
\IEEEauthorblockN{Ishaan Bhola}
\IEEEauthorblockA{SuperAGI Research}}

\begin{document}

\bstctlcite{BSTcontrol}

\maketitle

\begin{abstract}
We compare eight language models with prediction-market prices on \polymarket and
\kalshi. The benchmark has 10{,}536 market moments, and the headline results use
the 4{,}865 held-out primary rows. The models never see a price or order book,
and most rows carry no news, so they work with less information than the market.
The market beats every model. The gap is in sorting, not calibration: the models
separate likely from unlikely outcomes less well than the crowd does. Resolution
accounts for 79 to 99 per cent of each model's shortfall, and no monotone
rescaling recovers more than about a fifth of it, or two fifths on the non-sports
rows, where the gap is widest. News improves sorting for nearly every model,
significantly only on the window whose news carries a leakage caveat, and never
to the market's level. The models are also wrong together. On rows the market got
right, two models land on the same wrong side 2.7 to 4.3 times as often as
independent forecasters would. Simulated forecasters that share only each
model's fitted line to the price reach 1.4 to 2.2. Adding each row's features or
its event still leaves them below the real rate. News reduces this agreement only
slightly, and we cannot tell missing information apart from shared training or
the shared prompt. No combination of the models, equal-weighted or learned,
matches the market. Returns are no worse in thin markets, though the accuracy
gap narrows in deeper order books, clearly on one window and less robustly on
another. These results are exploratory.
We release the benchmark, model outputs and code,\footnote{Code: \url{https://github.com/TransformerOptimus/llm-vs-prediction-markets}. Data: \url{https://huggingface.co/datasets/SuperAGI/llm-vs-prediction-markets} and \url{https://huggingface.co/datasets/SuperAGI/llm-vs-prediction-markets-news}.}
except one window's market data, which cannot be redistributed.
\end{abstract}

\section{Introduction}
\label{sec:intro}

A prediction market turns a question about the future into a contract that pays
one dollar if the answer is Yes and nothing if it is No. Its trading price is a
probability with money behind it, and decades of work have found those prices
hard to beat~\citep{wolfers2004}. Recent studies report that large language
models now forecast about as well as human crowds~\citep{schoenegger2024}, beat
the median forecaster on public tournaments~\citep{lu2025}, and, in one
recent workshop paper on prediction markets, match the price on accuracy while
earning higher returns~\citep{henry2026beyond}. If that is right, it is a notable claim about
machine judgment. It is also hard to test, because three things have to be true
of the comparison.

\textbf{The market has to be trading.} On both venues a fresh listing carries a
one-cent bid against a ninety-nine-cent ask, and the midpoint is fifty cents whatever the event's real chance. Every row of the two live-book windows has a live book at the
forecast moment: quotes on both sides, with a spread of ten cents or less. The third, \polybench's published week, was drawn without that rule, and we rest
no claim on it alone.

\textbf{The model has to form its own number.} If a model is shown the market
price, whatever it returns is contaminated by the number it was handed. Language
models move markedly toward a crowd estimate when shown
one~\citep{schoenegger2024}. No model in this study sees the price, the best bid,
the best ask, the depth or the book; it sees the question, the resolution rules,
the scheduled close and a frozen news snapshot.

\textbf{The model must not already know the answer.} Restricting retrieval by date
does not prevent leakage: one audit found major post-cutoff information in 71
and 81 per cent of date-filtered pages, with the answer revealed outright for 41
and 55 per cent~\citep{ellahib2026}. A model forecasts a row only if its exact published
version was released before that row's outcome could be known, the news was
captured before the forecast moment, and no model performs a live web search.

With those three conditions in place, the market is more accurate than every
model in every depth bucket on the two live-book windows. The gap is resolution
rather than calibration: no monotone rescaling recovers more than about a fifth
overall. The losses concentrate where a model contradicts the crowd
(Section~\ref{sec:results-crowd}). The models also err together: on rows the
market got right, two models land on the same wrong side 2.7 to 4.3 times as
often as independent forecasters would. Controlling for what they were jointly
given leaves that rate well above what those inputs alone produce, and adding
news lowers their agreement only slightly; information none of them had, shared training and a shared prompt
remain. No combination of the models reaches the market
(Section~\ref{sec:results-correlated}).

We contribute a replay benchmark of 10{,}536 market moments on two venues, a
price-blind evaluation harness (the code that prompts each model and records its
answer) run over eight release-date-eligible models, the finding
that the accuracy gap lies on the resolution axis, checked against recalibration and
learned combination, and a correlated-error measure tested against shared
shrinkage, the observable features of a row and the event itself.

\begin{figure*}[!tbp]
\centering
\begin{tikzpicture}
\begin{groupplot}[
  paperaxis,
  group style={group size=2 by 1, horizontal sep=6pt},
  width=0.5\linewidth, height=0.35\linewidth,
  xmin=0, xmax=1, ymin=0, ymax=1,
  xtick={0,0.25,0.5,0.75,1}, ytick={0,0.25,0.5,0.75,1},
  xlabel={Market price (mean in band)},
  grid=major,
  legend columns=3,
]
\nextgroupplot[title={\winB (\polymarket)}, ylabel={Mean model forecast}, legend to name=legFc,]
\addplot[mdl/market, forget plot, no marks, line width=0.6pt] coordinates {(0,0) (1,1)};
\addplot[black, forget plot, solid, line width=1.0pt, mark=*, mark size=1.6pt] coordinates {(0.134,0.218) (0.391,0.397) (0.605,0.514) (0.852,0.604)};
\addplot[black, forget plot, densely dotted, line width=1.0pt, mark=o, mark size=1.6pt, mark options={solid}] coordinates {(0.134,0.201) (0.391,0.380) (0.605,0.470) (0.852,0.507)};
\addplot[gray, forget plot, only marks, mark=x, mark size=2.6pt, line width=0.8pt] coordinates {(0.134,0.128) (0.391,0.346) (0.605,0.585) (0.852,0.907)};
\addplot[mdl/gpt-5.2, forget plot, only marks, papermark] coordinates {(0.148,0.207) (0.846,0.579)};
\addplot[mdl/gpt-oss-120b, forget plot, only marks, papermark] coordinates {(0.148,0.228) (0.846,0.490)};
\addplot[mdl/kimi-k2.5, forget plot, only marks, papermark] coordinates {(0.148,0.220) (0.846,0.563)};
\addplot[mdl/deepseek-v3.2, forget plot, only marks, papermark] coordinates {(0.148,0.245) (0.846,0.575)};
\addplot[mdl/gpt-5.5, forget plot, only marks, papermark] coordinates {(0.148,0.209) (0.846,0.607)};
\addplot[mdl/glm-5.1, forget plot, only marks, papermark] coordinates {(0.148,0.225) (0.846,0.608)};
\addplot[mdl/kimi-k2.6, forget plot, only marks, papermark] coordinates {(0.147,0.216) (0.846,0.582)};
\addplot[mdl/deepseek-v4-pro, forget plot, only marks, papermark] coordinates {(0.148,0.215) (0.846,0.637)};
\addlegendimage{mdl/gpt-5.2, only marks, papermark}\addlegendentry{\mGptFiveTwo}
\addlegendimage{mdl/gpt-oss-120b, only marks, papermark}\addlegendentry{\mGptOss}
\addlegendimage{mdl/kimi-k2.5, only marks, papermark}\addlegendentry{\mKimiKTwoFive}
\addlegendimage{mdl/deepseek-v3.2, only marks, papermark}\addlegendentry{\mDeepSeekVThreeTwo}
\addlegendimage{mdl/gpt-5.5, only marks, papermark}\addlegendentry{\mGptFiveFive}
\addlegendimage{mdl/glm-5.1, only marks, papermark}\addlegendentry{\mGlmFiveOne}
\addlegendimage{mdl/kimi-k2.6, only marks, papermark}\addlegendentry{\mKimiKTwoSix}
\addlegendimage{mdl/deepseek-v4-pro, only marks, papermark}\addlegendentry{\mDeepSeekVFourPro}
\addlegendimage{mdl/market, no marks, line width=0.6pt}\addlegendentry{Market price (diagonal)}
\addlegendimage{black, solid, line width=1.0pt, mark=*, mark size=1.6pt}\addlegendentry{All models, with news}
\addlegendimage{black, densely dotted, line width=1.0pt, mark=o, mark size=1.6pt, mark options={solid}}\addlegendentry{All models, news removed}
\addlegendimage{gray, only marks, mark=x, mark size=2.6pt, line width=0.8pt}\addlegendentry{Share resolved Yes}
\nextgroupplot[title={\winC (\kalshi)}, yticklabels={},]
\addplot[mdl/market, forget plot, no marks, line width=0.6pt] coordinates {(0,0) (1,1)};
\addplot[black, forget plot, solid, line width=1.0pt, mark=*, mark size=1.6pt] coordinates {(0.129,0.188) (0.366,0.400) (0.620,0.545) (0.846,0.629)};
\addplot[black, forget plot, densely dotted, line width=1.0pt, mark=o, mark size=1.6pt, mark options={solid}] coordinates {(0.129,0.166) (0.366,0.370) (0.620,0.519) (0.846,0.574)};
\addplot[gray, forget plot, only marks, mark=x, mark size=2.6pt, line width=0.8pt] coordinates {(0.129,0.142) (0.366,0.370) (0.620,0.635) (0.846,0.867)};
\addplot[mdl/gpt-5.2, forget plot, only marks, papermark] coordinates {(0.132,0.203) (0.843,0.640)};
\addplot[mdl/gpt-oss-120b, forget plot, only marks, papermark] coordinates {(0.132,0.222) (0.843,0.546)};
\addplot[mdl/kimi-k2.5, forget plot, only marks, papermark] coordinates {(0.132,0.211) (0.843,0.601)};
\addplot[mdl/deepseek-v3.2, forget plot, only marks, papermark] coordinates {(0.132,0.235) (0.843,0.587)};
\addplot[mdl/gpt-5.5, forget plot, only marks, papermark] coordinates {(0.132,0.196) (0.843,0.642)};
\addplot[mdl/glm-5.1, forget plot, only marks, papermark] coordinates {(0.132,0.221) (0.843,0.624)};
\addplot[mdl/kimi-k2.6, forget plot, only marks, papermark] coordinates {(0.132,0.210) (0.843,0.598)};
\addplot[mdl/deepseek-v4-pro, forget plot, only marks, papermark] coordinates {(0.132,0.205) (0.843,0.670)};

\end{groupplot}
\end{tikzpicture}

\pgfplotslegendfromname{legFc}
\caption{No model sees the market price, yet the forecasts flatten against it. Black lines
are all models pooled on news-bearing rows, with (solid) and without (dotted) the news, in
four price bands. Grey crosses are the actual Yes share on those rows. Coloured markers are each model's
mean forecast in the lowest and highest band, over all primary rows. Test split; pooled lines
use news-bearing rows, per-model markers use every row. Top-band Yes share: 91 and 87 per cent
on news-bearing rows, 86 and 84 on all.}
\label{fig:forecast-vs-price}
\end{figure*}
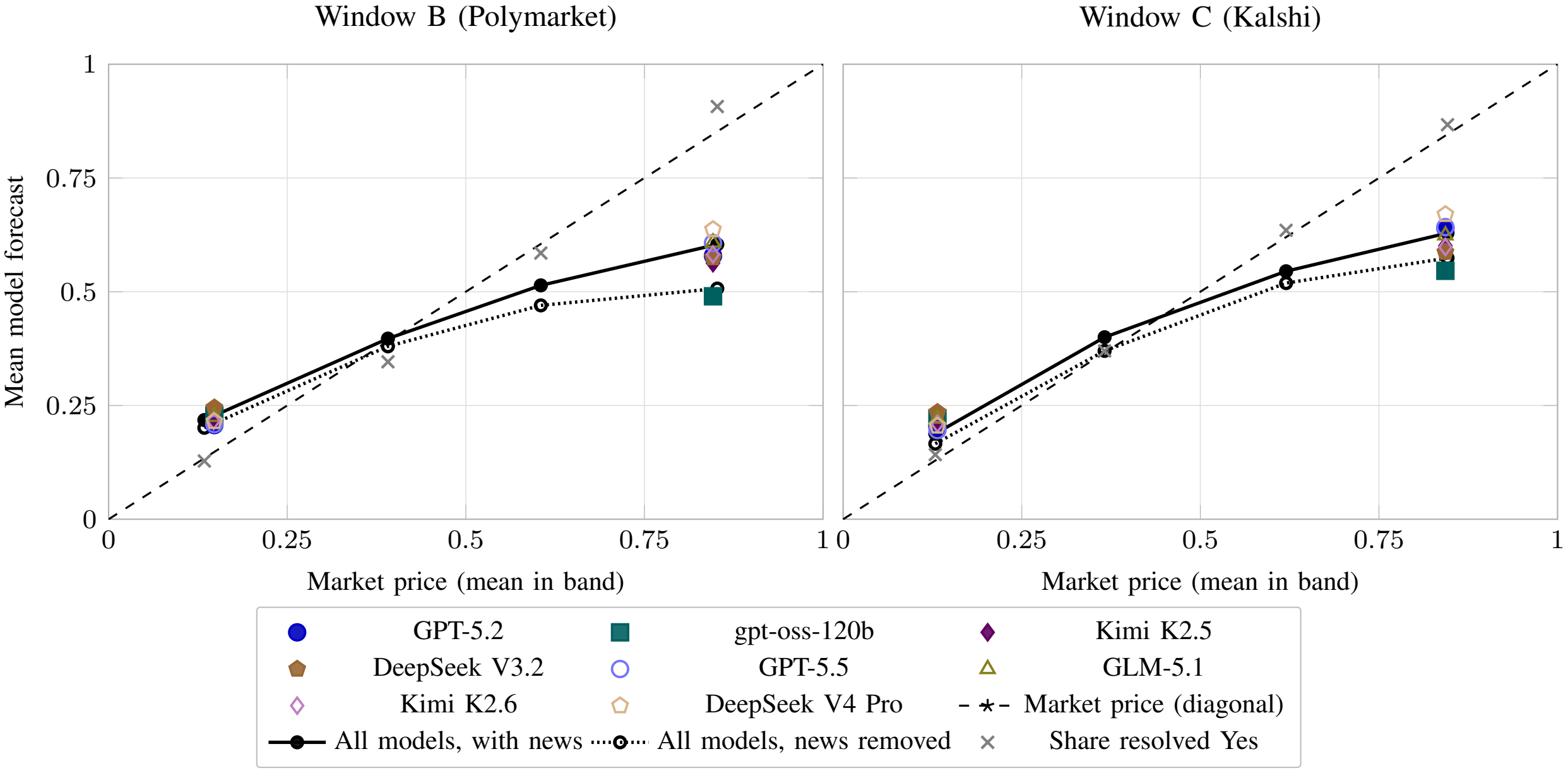

\section{Related Work}
\label{sec:related}

\textbf{Language models as forecasters.} An ensemble of twelve models matches
a human crowd on tournament questions~\citep{schoenegger2024}, and frontier models now score better than the
median Metaculus forecaster but behind assembled
experts~\citep{lu2025}. Pairing thousands of tournament questions with a
date-organised news corpus left model accuracy far below a human expert
baseline, though retrieval helped~\citep{zou2022}. On a rolling benchmark,
expert forecasters still beat the best model at $p < 0.001$~\citep{karger2025}.
A retrieval system scored 0.179 in Brier against the crowd's 0.149, passing it
only on selected subsets~\citep{halawi2024}.

Models trading live on \polymarket and \kalshi returned $-16$ to $-31$ per cent
on \kalshi over 57 days~\citep{zhang2026arena}.
A recent workshop paper~\citep{henry2026beyond} reports a model whose accuracy
is indistinguishable from the price. Our design differs on all three counts of
Section~\ref{sec:intro}. Profit need not track accuracy: a forecaster less
accurate than the price can still profit by disagreeing with it~\citep{gu2026prophets}.

\textbf{What the model is shown.}
\polybench~\citep{cheng2026polybench} covers 38{,}666 binary \polymarket markets
in February 2026, but its prompt injects order-book spreads and midpoint prices.
So does Prophet Arena~\citep{yang2025prophetarena}, whose frontier models match
the market in Brier score and beat it on calibration and return.
\winA of our benchmark is \polybench's published data: we reuse its market rows
and news, not its protocol. Every model here is asked with no price, bid, ask
or book in the prompt, as in Hindcast~\citep{ye2026hindcast}, which replays 216
\polymarket markets with small open-weight models but does not compare their
Brier score with the price's.

\textbf{What the price is.} Thin markets carry known distortions, such as the
favourite-longshot bias, under which cheap contracts are overbet~\citep{snowberg2010}.
Our models do buy longshots when they lean against the crowd, and lose on them
through fees and mispricing in proportions that vary by window
(Section~\ref{sec:results-crowd}).

\textbf{Leakage.} Date-filtered retrieval does not prevent
leakage~\citep{ellahib2026}, so we use no retrieval at forecast time and admit a
model by its published release date (Section~\ref{sec:models}).

\textbf{Scoring.} We score with the Brier score~\citep{brier1950} and split it
with Murphy's partition~\citep{murphy1973}. Binning is not
harmless~\citep{stephenson2008}, so we repeat the decomposition without bins
using isotonic regression~\citep{dimitriadis2021}; the attribution to resolution is
unchanged (Section~\ref{sec:results-sorting}). We also refit each model with a
Platt sigmoid~\citep{platt1999} on held-out data.

\textbf{Correlated errors.} Across more than 350 models, two models that are both
wrong give the same wrong answer 60 per cent of the time, and the correlation is
strongest among the largest~\citep{kim2025correlated}. Three models on 568
forecasting questions show a mean pairwise error correlation of
0.77~\citep{spiro2026}. We
correlate departures from the market price instead, because raw error correlation
overstates agreement when forecasts move little relative to outcomes, and provide
a shrinkage simulation as the null
(Section~\ref{sec:results-correlated}). When decision makers adopt the same
rule, errors become structural~\citep{kleinberg2021}, and the right amount of
extremizing falls to nothing as forecasters' information
overlaps~\citep{satopaa2016}.

\section{Benchmark}
\label{sec:benchmark}

\textbf{A row is a market-moment.} One row is one market at one instant. The
model-visible part is the question, event title, resolution rules, scheduled close
and a frozen news snapshot. The analysis-only part (order book, price, outcome,
price path, fee schedule) is never shown to any model; the separation is enforced
in the harness.

\textbf{Three windows, never pooled.} \winA is \polybench's February 2026 week on
\polymarket~\citep{cheng2026polybench}, with every model asked under our protocol. \winC is
\kalshi over four weeks in May--June 2026, and \winB is \polymarket over 26
days in July--August 2026 (Table~\ref{tab:benchmark}). The letters are labels, not calendar order.

\textbf{Sampling.} Each market enters at most once, on the first day its 18:00
UTC order book is live: quotes on both sides, spread ten cents or less. Each day contributes 120
non-ladder rows (24 from each of five per-day depth groups, not the analysis
buckets of Table~\ref{tab:benchmark}) plus 20 ladder rows; one \winB day had
only 99 eligible non-ladder markets.
Ladders (\emph{Bitcoin above \$70k, \$72k, \$74k}) stay out of the primary set and are scored on their own in
Section~\ref{sec:results-market}.
\winA was drawn without the live-book rule; we use its rows as \polybench
published them.

\textbf{The market's probability.} We take the crowd's probability to be the
midpoint of the best bid and best ask at the forecast moment. \winB and \winC
store that midpoint directly. On \winA the stored price is a stale sweep, so we
recompute the midpoint from the book for consistency across windows.

\textbf{News.} For \winB and \winC we built a frozen snapshot from the Common
Crawl news archive, captured strictly before the forecast moment; rows whose
news carries a late dateline are dropped. \winA keeps the articles \polybench
supplied, stamped as fetched at the forecast moment; 159 of its rows carry a
dateline at least two days after that stamp, so those articles were fetched
later, and the rows are dropped. About seven in ten \winB and \winC rows have no
news at all, so results distinguish two arms: rows with news and all rows. The attachment rules are in
Appendix~\ref{app:newsattach}.

\textbf{The primary analysis set.} Headline numbers use a filtered subset.
Ladder rows go because their prices are formulas. Rows whose end date appears to
have moved go because the model may have answered a different question from the
one that settled; detection relies on internal inconsistency (slug date versus
game start, or scheduled close versus a date in the question text), so a clean
edit that left no trace would pass (Section~\ref{sec:limitations}). This fires
on 253 \winB rows and none elsewhere. Late-dateline rows go for the leakage
reason above (159 of 2{,}997 on \winA). Rows priced outside 0.05 to 0.95 go
because near the boundaries one surprise swamps the comparison. What remains is
1{,}550, 1{,}865 and 2{,}669 rows.

\textbf{Split.} Each window's primary set is divided 20 per cent calibration and
80 per cent test, drawn within each window-by-depth-bucket-by-sports cell so the
two halves match in composition, under a fixed seed. The recalibration control of Section~\ref{sec:evaluation} is fitted on the
calibration split, so it never sees the rows it is judged on.

\textbf{Depth.} Depth is the dollars resting on the five best prices on each side
of the Yes book at the forecast moment. Each window's primary set is cut into
five equal-count buckets (Table~\ref{tab:benchmark}), formed within a window, so
bucket~1 always means thin relative to that window.

\textbf{Fees.} Trading results charge each venue's real taker-fee schedule per
row; both schedules peak at even money, which is where most disputed trades sit.
The exact formulas are in Appendix~\ref{app:feeformula}.

\begin{table*}[!tbp]
\centering
\caption{The benchmark. \emph{Drawn} is every row sampled; \emph{in play} drops the 159
\winA late-dateline rows. The primary set drops ladders, 253 moved-end-date \winB rows, and
prices outside 0.05--0.95; headline numbers use its test split. Depth cuts are the four
boundaries between five equal-count buckets within each window.}
\label{tab:benchmark}
\begingroup\footnotesize\setlength{\tabcolsep}{3pt}%
\begin{tabular}{@{}lllrrrrrrl@{}}
\toprule
 & & & \multicolumn{2}{c}{All rows} & \multicolumn{4}{c}{Primary set} & \\
\cmidrule(lr){4-5}\cmidrule(lr){6-9}
Window & Venue & Dates & Drawn & In play & Rows & Test split & With news & Sports & Depth cuts (\$) \\
\midrule
A & \polymarket (\polybench) & 6--12 Feb 2026 & 2{,}997 & 2{,}838 & 1{,}550 & 1{,}248 & 1{,}434 & 82\% & 293 / 619 / 1{,}672 / 11{,}334 \\
B & \polymarket & 15 Jul--9 Aug 2026 & 3{,}619 & 3{,}619 & 1{,}865 & 1{,}480 & 563 & 73\% & 330 / 775 / 1{,}676 / 4{,}421 \\
C & \kalshi & 14 May--10 Jun 2026 & 3{,}920 & 3{,}920 & 2{,}669 & 2{,}137 & 752 & 81\% & 566 / 1{,}472 / 2{,}692 / 4{,}761 \\
\bottomrule
\end{tabular}
\endgroup

\end{table*}

\section{Models and Evaluation Harness}
\label{sec:models}

\textbf{Roster and eligibility.} Eight models are scored. A model may forecast a
row only if its exact published version was released before the row's outcome
could be known; in practice every model was released before its first window
opened. The four models published between August 2025 and January 2026
run on all three windows. The four published between 7 and 24 April 2026 are ineligible for \winA (February 2026) and eligible for \winC (May to June) and \winB (July to August). The rule is a
property of dates rather than of a leakage test that might fail silently. The
full roster is in Appendix~\ref{app:roster}.

\textbf{Hosts and settings.} \mGptFiveTwo and \mGptFiveFive are served by their
developer; OpenAI returned dated snapshots on every call, confirming the
checkpoint did not change. Every open-weight model is pinned to a single host
with fallback routing off, and the served model string is checked on every reply.
Settings are fixed: temperature 0 where the host accepts it, one sample per row, 4{,}000-token reply limit.
Thinking is a reasoning-effort level of \emph{medium} on the OpenAI models and
\mGptOss, and a 1{,}000-token budget on the others; the asymmetry cannot be
removed (Section~\ref{sec:limitations}).

\textbf{Prompt.} Every model receives the same template
(Appendix~\ref{app:prompt}), requiring a final \code{PROBABILITY:} line. It
contains no price, bid, ask, depth or book. All scored calls use this one template.

\textbf{Forced answers.} An unparseable reply is re-asked once with a stricter
instruction; a second failure is recorded as failed. Across all scored runs 79
rows failed, all from four models, 42 inside the primary set. On the test split, filling every failure with 0.5 moves no Brier edge by more
than 0.0011; filling each with the worst possible answer moves none by more than
0.0077, always in the direction
that makes the models look worse. The re-ask was needed on 4 to 14 per cent of rows for \mKimiKTwoFive, about
5 per cent for \mDeepSeekVFourPro and at most 3 per cent for every other model.

\textbf{Leak checks at call time.} Two checks run before every call. The first
rejects a row whose news capture time is not strictly before its forecast moment.
The second scans for a dateline two or more days after the forecast moment,
besides the benchmark's own flag, which is anchored on the capture time
(Appendix~\ref{app:newsattach}). A row that would leak is never sent.

\textbf{Memory probe.} Every news-bearing row is asked again with the news
removed. The pair measures what the news was worth and flags rows a model may
have memorised; flag rates over whole probe runs are 0.8 to 2.3 per cent. Appendix~\ref{app:memory}
gives the rule and a validation exercise whose result is genuinely inconclusive
(Section~\ref{sec:limitations}).

\textbf{Scale and cost.} The study is 97{,}465 model calls, costing about \$620.

\section{Evaluation}
\label{sec:evaluation}

\textbf{Accuracy.} We score with the Brier score~\citep{brier1950},
$\mathrm{BS}(p) = n^{-1}\sum(p_i - y_i)^2$, and compare a model with the crowd
by the \emph{Brier edge} $\Delta = \mathrm{BS}(q) - \mathrm{BS}(p)$, so positive
means the model was more accurate. We report the difference rather than two
levels because the level depends on how hard a window's questions happened to be.

\textbf{Splitting the score.} We separate the Brier score with Murphy's
partition~\citep{murphy1973},
\begin{equation}
\mathrm{BS} \;=\; \underbrace{\mathrm{REL}}_{\text{calibration error}}
\;-\; \underbrace{\mathrm{RES}}_{\text{sorting}}
\;+\; \underbrace{\mathrm{UNC}}_{\text{fixed by outcomes}},
\label{eq:murphy}
\end{equation}
computed over ten equal-width bins. Reliability measures whether stated
probabilities are honest; resolution measures whether the forecaster separates
events that happen from events that do not. Uncertainty depends only on the
outcomes, so it cancels from the edge.

\textbf{Recalibration control.} If the gap were a calibration failure it could be
repaired after the fact by rescaling. We test that directly, fitting the
two-parameter Platt sigmoid~\citep{platt1999} to each model's probabilities on the
calibration split and scoring the mapped probabilities on the test split. We
report the fraction of the Brier gap it recovers.

\textbf{Money.} We simulate trading from the book at the forecast moment: if the
model's probability is above the best ask we buy Yes, if below the best bid we
buy No, otherwise no trade. Each venue's real taker fee is charged. Rows with a
one-sided or crossed book, or a spread wider than 0.50, are never traded. Returns
are per dollar staked.

\textbf{Direction.} A model \emph{leans with the crowd} on a row when its
probability sits further toward the side the market already favours than the
market price does, and \emph{against} the crowd when it sits on the far side of
the price from that side. A model exactly at the price, or any model on a row the
market prices at exactly 0.5, leans neither way, which is why the two shares do
not sum to one. A model that says 0.60 when the market says 0.70 counts as leaning against
the crowd, even though both favour Yes; the model is less confident, not
contradicting.

\textbf{News value.} The value of news is the Brier score without it minus the
Brier score with it, so positive means the news helped. A forecast moved
\emph{toward} the market when the with-news answer is closer to the price;
movements smaller than 0.02 count as neither toward nor away.

\textbf{Correlated errors.} Raw error correlation overstates shared judgment when
forecasts move little relative to outcomes, so the primary measure correlates
\emph{departures from the market price}, $p-q$; because two forecasters that
shrink toward the same base rate agree on departures regardless, we fit each
model's own shrinkage and correlate the residuals. The null is simulated
forecasters carrying each model's fitted shrinkage but independent noise.
\emph{Wrong together} is the share of model pairs on the same incorrect side of
even money, compared with the independent rate. Equations and construction
are in Appendix~\ref{app:correlmethod}.

\textbf{Exploratory status.} The analyses in this paper, including the scripts
of Appendix~\ref{app:exploratory}, are exploratory.

\textbf{Depth.} We measure whether losses grow as the book thins by the
thin-minus-deep return gap and the slope of return on the natural log of depth.

\textbf{Uncertainty.} All intervals are 95 per cent bootstrap ranges resampling
\emph{events} rather than rows, because markets within one event move together
and resampling rows would give intervals that are too narrow. The main tables use
2{,}000 resamples; exploratory scripts use 1{,}000.

\textbf{Which rows a number uses.} Every result is computed on the test split
or a named subset of it. The exceptions are Table~\ref{tab:benchmark}, which
describes the benchmark, counts over whole runs (failures, probe flag rates), and
the cross-fitted variants below. The calibration split is used to fit the recalibration
control and the combination rules, which are then scored on the test split; the
cross-fitted variants score every row because no held-out set
remains (Figure~\ref{fig:recalibration}). Unless a number is explicitly about
news it is the all-rows arm.

\textbf{Gates and quarantine.} A calibration gate on model-window-bucket cells
(Appendix~\ref{app:gate}) and the memory-probe quarantine
(Appendix~\ref{app:memory}) apply only to the convergence test of
Appendix~\ref{app:convergence}. Every other number, Table~\ref{tab:crowd}
included, uses all rows, flagged ones too.

\section{Results}
\label{sec:results}

\subsection{The market beats every model}
\label{sec:results-market}

\begin{figure*}[!tbp]
\centering
\begin{tikzpicture}
\begin{groupplot}[
  paperaxis,
  group style={group size=2 by 1, horizontal sep=6pt},
  width=0.5\linewidth, height=0.25\linewidth,
  xmin=0.5, xmax=5.5, xtick={1,2,3,4,5},
  xticklabels={1 thin,2,3,4,5 deep},
  xlabel={Depth bucket},
  ymin=-0.11, ymax=0.02,
  ytick={-0.10,-0.08,-0.06,-0.04,-0.02,0},
  scaled y ticks=false,
  yticklabel style={/pgf/number format/fixed, /pgf/number format/precision=2},
  ymajorgrids,
  legend columns=4,
]
\nextgroupplot[title={\winB (\polymarket)}, ylabel={Brier edge (market $-$ model)}, legend to name=legFa,]
\addplot[gray!60, line width=0.4pt, forget plot] coordinates {(0.5,0) (5.5,0)};
\addplot+[mdl/gpt-5.2, forget plot, only marks, mark size=1.5pt, error bars/.cd, y dir=both, y explicit, error bar style={line width=0.5pt}, error mark options={mark size=0pt}] coordinates {(0.685,-0.0268) +- (0,0) -= (0,0.0220) += (0,0.0221) (1.685,-0.0343) +- (0,0) -= (0,0.0223) += (0,0.0215) (2.685,-0.0355) +- (0,0) -= (0,0.0228) += (0,0.0226) (3.685,-0.0209) +- (0,0) -= (0,0.0165) += (0,0.0159) (4.685,-0.0101) +- (0,0) -= (0,0.0150) += (0,0.0134)};
\addplot+[mdl/gpt-oss-120b, forget plot, only marks, mark size=1.5pt, error bars/.cd, y dir=both, y explicit, error bar style={line width=0.5pt}, error mark options={mark size=0pt}] coordinates {(0.775,-0.0447) +- (0,0) -= (0,0.0276) += (0,0.0270) (1.775,-0.0484) +- (0,0) -= (0,0.0220) += (0,0.0215) (2.775,-0.0568) +- (0,0) -= (0,0.0234) += (0,0.0256) (3.775,-0.0410) +- (0,0) -= (0,0.0237) += (0,0.0231) (4.775,-0.0175) +- (0,0) -= (0,0.0230) += (0,0.0195)};
\addplot+[mdl/kimi-k2.5, forget plot, only marks, mark size=1.5pt, error bars/.cd, y dir=both, y explicit, error bar style={line width=0.5pt}, error mark options={mark size=0pt}] coordinates {(0.865,-0.0323) +- (0,0) -= (0,0.0238) += (0,0.0237) (1.865,-0.0408) +- (0,0) -= (0,0.0236) += (0,0.0224) (2.865,-0.0352) +- (0,0) -= (0,0.0197) += (0,0.0198) (3.865,-0.0304) +- (0,0) -= (0,0.0197) += (0,0.0187) (4.865,-0.0083) +- (0,0) -= (0,0.0145) += (0,0.0129)};
\addplot+[mdl/deepseek-v3.2, forget plot, only marks, mark size=1.5pt, error bars/.cd, y dir=both, y explicit, error bar style={line width=0.5pt}, error mark options={mark size=0pt}] coordinates {(0.955,-0.0309) +- (0,0) -= (0,0.0250) += (0,0.0226) (1.955,-0.0403) +- (0,0) -= (0,0.0229) += (0,0.0217) (2.955,-0.0366) +- (0,0) -= (0,0.0214) += (0,0.0214) (3.955,-0.0166) +- (0,0) -= (0,0.0163) += (0,0.0150) (4.955,-0.0119) +- (0,0) -= (0,0.0152) += (0,0.0139)};
\addplot+[mdl/gpt-5.5, forget plot, only marks, mark size=1.5pt, error bars/.cd, y dir=both, y explicit, error bar style={line width=0.5pt}, error mark options={mark size=0pt}] coordinates {(1.045,-0.0156) +- (0,0) -= (0,0.0203) += (0,0.0198) (2.045,-0.0275) +- (0,0) -= (0,0.0205) += (0,0.0189) (3.045,-0.0378) +- (0,0) -= (0,0.0239) += (0,0.0226) (4.045,-0.0185) +- (0,0) -= (0,0.0166) += (0,0.0162) (5.045,-0.0076) +- (0,0) -= (0,0.0147) += (0,0.0130)};
\addplot+[mdl/glm-5.1, forget plot, only marks, mark size=1.5pt, error bars/.cd, y dir=both, y explicit, error bar style={line width=0.5pt}, error mark options={mark size=0pt}] coordinates {(1.135,-0.0321) +- (0,0) -= (0,0.0250) += (0,0.0230) (2.135,-0.0442) +- (0,0) -= (0,0.0252) += (0,0.0231) (3.135,-0.0350) +- (0,0) -= (0,0.0211) += (0,0.0211) (4.135,-0.0214) +- (0,0) -= (0,0.0186) += (0,0.0180) (5.135,-0.0093) +- (0,0) -= (0,0.0165) += (0,0.0137)};
\addplot+[mdl/kimi-k2.6, forget plot, only marks, mark size=1.5pt, error bars/.cd, y dir=both, y explicit, error bar style={line width=0.5pt}, error mark options={mark size=0pt}] coordinates {(1.225,-0.0248) +- (0,0) -= (0,0.0212) += (0,0.0216) (2.225,-0.0419) +- (0,0) -= (0,0.0240) += (0,0.0216) (3.225,-0.0308) +- (0,0) -= (0,0.0221) += (0,0.0210) (4.225,-0.0271) +- (0,0) -= (0,0.0186) += (0,0.0175) (5.225,-0.0073) +- (0,0) -= (0,0.0149) += (0,0.0130)};
\addplot+[mdl/deepseek-v4-pro, forget plot, only marks, mark size=1.5pt, error bars/.cd, y dir=both, y explicit, error bar style={line width=0.5pt}, error mark options={mark size=0pt}] coordinates {(1.315,-0.0359) +- (0,0) -= (0,0.0261) += (0,0.0273) (2.315,-0.0486) +- (0,0) -= (0,0.0250) += (0,0.0251) (3.315,-0.0393) +- (0,0) -= (0,0.0262) += (0,0.0237) (4.315,-0.0195) +- (0,0) -= (0,0.0190) += (0,0.0169) (5.315,-0.0060) +- (0,0) -= (0,0.0175) += (0,0.0148)};
\addlegendimage{mdl/gpt-5.2, only marks, papermark}\addlegendentry{\mGptFiveTwo}
\addlegendimage{mdl/gpt-oss-120b, only marks, papermark}\addlegendentry{\mGptOss}
\addlegendimage{mdl/kimi-k2.5, only marks, papermark}\addlegendentry{\mKimiKTwoFive}
\addlegendimage{mdl/deepseek-v3.2, only marks, papermark}\addlegendentry{\mDeepSeekVThreeTwo}
\addlegendimage{mdl/gpt-5.5, only marks, papermark}\addlegendentry{\mGptFiveFive}
\addlegendimage{mdl/glm-5.1, only marks, papermark}\addlegendentry{\mGlmFiveOne}
\addlegendimage{mdl/kimi-k2.6, only marks, papermark}\addlegendentry{\mKimiKTwoSix}
\addlegendimage{mdl/deepseek-v4-pro, only marks, papermark}\addlegendentry{\mDeepSeekVFourPro}
\nextgroupplot[title={\winC (\kalshi)}, yticklabels={},]
\addplot[gray!60, line width=0.4pt, forget plot] coordinates {(0.5,0) (5.5,0)};
\addplot+[mdl/gpt-5.2, forget plot, only marks, mark size=1.5pt, error bars/.cd, y dir=both, y explicit, error bar style={line width=0.5pt}, error mark options={mark size=0pt}] coordinates {(0.685,-0.0552) +- (0,0) -= (0,0.0221) += (0,0.0220) (1.685,-0.0519) +- (0,0) -= (0,0.0173) += (0,0.0174) (2.685,-0.0302) +- (0,0) -= (0,0.0137) += (0,0.0142) (3.685,-0.0272) +- (0,0) -= (0,0.0154) += (0,0.0145) (4.685,-0.0216) +- (0,0) -= (0,0.0139) += (0,0.0142)};
\addplot+[mdl/gpt-oss-120b, forget plot, only marks, mark size=1.5pt, error bars/.cd, y dir=both, y explicit, error bar style={line width=0.5pt}, error mark options={mark size=0pt}] coordinates {(0.775,-0.0461) +- (0,0) -= (0,0.0210) += (0,0.0204) (1.775,-0.0603) +- (0,0) -= (0,0.0219) += (0,0.0210) (2.775,-0.0309) +- (0,0) -= (0,0.0165) += (0,0.0162) (3.775,-0.0387) +- (0,0) -= (0,0.0176) += (0,0.0174) (4.775,-0.0398) +- (0,0) -= (0,0.0191) += (0,0.0190)};
\addplot+[mdl/kimi-k2.5, forget plot, only marks, mark size=1.5pt, error bars/.cd, y dir=both, y explicit, error bar style={line width=0.5pt}, error mark options={mark size=0pt}] coordinates {(0.865,-0.0488) +- (0,0) -= (0,0.0229) += (0,0.0222) (1.865,-0.0496) +- (0,0) -= (0,0.0191) += (0,0.0188) (2.865,-0.0290) +- (0,0) -= (0,0.0145) += (0,0.0141) (3.865,-0.0285) +- (0,0) -= (0,0.0152) += (0,0.0155) (4.865,-0.0247) +- (0,0) -= (0,0.0139) += (0,0.0142)};
\addplot+[mdl/deepseek-v3.2, forget plot, only marks, mark size=1.5pt, error bars/.cd, y dir=both, y explicit, error bar style={line width=0.5pt}, error mark options={mark size=0pt}] coordinates {(0.955,-0.0516) +- (0,0) -= (0,0.0217) += (0,0.0211) (1.955,-0.0604) +- (0,0) -= (0,0.0213) += (0,0.0194) (2.955,-0.0330) +- (0,0) -= (0,0.0145) += (0,0.0144) (3.955,-0.0274) +- (0,0) -= (0,0.0148) += (0,0.0145) (4.955,-0.0287) +- (0,0) -= (0,0.0147) += (0,0.0148)};
\addplot+[mdl/gpt-5.5, forget plot, only marks, mark size=1.5pt, error bars/.cd, y dir=both, y explicit, error bar style={line width=0.5pt}, error mark options={mark size=0pt}] coordinates {(1.045,-0.0273) +- (0,0) -= (0,0.0180) += (0,0.0181) (2.045,-0.0405) +- (0,0) -= (0,0.0167) += (0,0.0173) (3.045,-0.0241) +- (0,0) -= (0,0.0131) += (0,0.0132) (4.045,-0.0251) +- (0,0) -= (0,0.0138) += (0,0.0140) (5.045,-0.0191) +- (0,0) -= (0,0.0133) += (0,0.0136)};
\addplot+[mdl/glm-5.1, forget plot, only marks, mark size=1.5pt, error bars/.cd, y dir=both, y explicit, error bar style={line width=0.5pt}, error mark options={mark size=0pt}] coordinates {(1.135,-0.0706) +- (0,0) -= (0,0.0252) += (0,0.0251) (2.135,-0.0527) +- (0,0) -= (0,0.0182) += (0,0.0179) (3.135,-0.0291) +- (0,0) -= (0,0.0141) += (0,0.0139) (4.135,-0.0303) +- (0,0) -= (0,0.0154) += (0,0.0146) (5.135,-0.0221) +- (0,0) -= (0,0.0139) += (0,0.0142)};
\addplot+[mdl/kimi-k2.6, forget plot, only marks, mark size=1.5pt, error bars/.cd, y dir=both, y explicit, error bar style={line width=0.5pt}, error mark options={mark size=0pt}] coordinates {(1.225,-0.0477) +- (0,0) -= (0,0.0213) += (0,0.0209) (2.225,-0.0538) +- (0,0) -= (0,0.0188) += (0,0.0188) (3.225,-0.0332) +- (0,0) -= (0,0.0163) += (0,0.0154) (4.225,-0.0361) +- (0,0) -= (0,0.0158) += (0,0.0154) (5.225,-0.0279) +- (0,0) -= (0,0.0137) += (0,0.0139)};
\addplot+[mdl/deepseek-v4-pro, forget plot, only marks, mark size=1.5pt, error bars/.cd, y dir=both, y explicit, error bar style={line width=0.5pt}, error mark options={mark size=0pt}] coordinates {(1.315,-0.0743) +- (0,0) -= (0,0.0281) += (0,0.0265) (2.315,-0.0534) +- (0,0) -= (0,0.0203) += (0,0.0203) (3.315,-0.0301) +- (0,0) -= (0,0.0147) += (0,0.0136) (4.315,-0.0281) +- (0,0) -= (0,0.0171) += (0,0.0164) (5.315,-0.0232) +- (0,0) -= (0,0.0142) += (0,0.0156)};

\end{groupplot}
\end{tikzpicture}

\pgfplotslegendfromname{legFa}
\caption{The market's Brier score minus each model's, per depth bucket; points below zero
mean the market was more accurate. All 80 points lie below zero and 71 of 80 ranges exclude
it; models share rows within a bucket, so the 80 cells are not independent tests. Test split
of the primary set, all rows; whole-window edges with intervals are in Table~\ref{tab:absolute}.}
\label{fig:brier-gap}
\end{figure*}
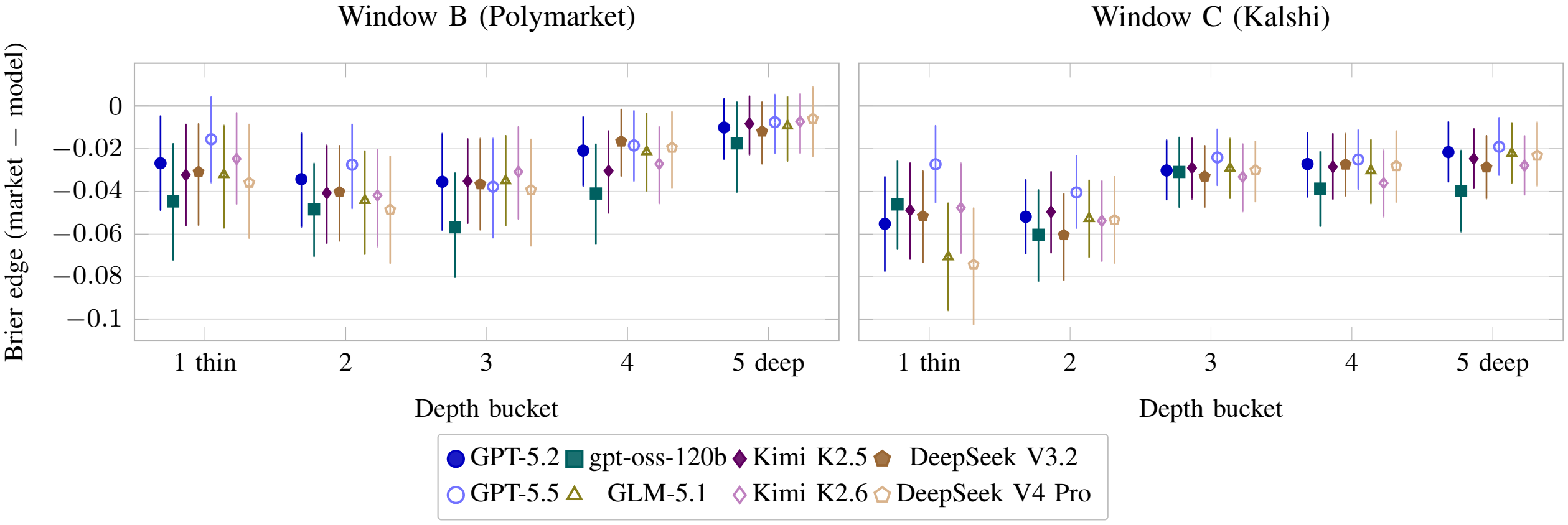

Every one of the 80 points in Figure~\ref{fig:brier-gap} lies below zero: on
\winB and \winC the market was more accurate than every model in every depth
bucket. The cells share rows across models, so the 80 describe the data rather
than confirm it 80 times; the independent variation is across windows and
buckets.

All 40 \winC cells are clear of zero; on \winB 31 of 40 are, and the nine that
are not form a pattern: the deepest bucket for all eight models, plus
\mGptFiveFive in the thinnest. The market's advantage is smallest in the
deepest bucket, consistent with the depth pattern of
Section~\ref{sec:results-depth}.

The models do beat a naive forecaster. Measured as skill against a forecaster
that always says the base rate, \market scores $+0.199$, $+0.207$ and $+0.232$ on
the three windows, and the roster average scores $+0.121$, $+0.085$ and $+0.072$.
As a counterfactual on the price, pulling the market toward the base rate along the roster's
average fitted line to it scores $+0.158$, $+0.168$ and $+0.194$, still better
than every model; that pull alone reproduces 52, 32 and 24 per cent of the
shortfall. The slope below one, which we call shrinkage, need not mean the
models hedge: a calibrated forecaster that knows less than the market falls back
toward the base rate in the same way, and on \winB and \winC the recalibration
fits of Section~\ref{sec:results-sorting} point away from hedging (on \winA,
where their slopes exceed one, toward it).

Whole-window gaps run from 0.0214 (\mGptFiveFive) to 0.0416 (\mGptOss) on \winB
and from 0.0272 to 0.0431 on \winC, every one clear of zero, as are all four on
\winA (Table~\ref{tab:absolute}). The spread between models is smaller than the
distance from any of them to the market.

Scoring every non-ladder in-play row instead, moved-end-date rows and extreme
prices included, gives Brier edges of $-0.0257$ to $-0.0455$ on \winB and
$-0.0281$ to $-0.0425$ on \winC; ladder rows on their own are worse still on \winB,
$-0.055$ to $-0.067$, and similar on \winC, $-0.024$ to $-0.037$. Every interval
is below zero.

\winA is the one window where the picture is not uniform: the edge is negative in
15 of 20 cells and clear in 8. It is also the smallest window, the only one drawn
without the live-book rule and the only one whose news came from live retrieval
rather than a frozen archive. We report it throughout but rest no claim on it
alone.

Part of the gap is information. News closes about a third of the sorting gap on
\winA and about a sixth on \winB, changing resolution by $-0.002$ to $+0.012$
and raising it for 18 of the 20 model-window pairs. The effect is individually
significant only on \winA, where three of four models have intervals above zero;
on \winB and \winC every per-model interval includes zero, and one model on each
(\mGlmFiveOne, \mDeepSeekVThreeTwo) goes slightly the other way. That \winA is the one window with a significant effect needs a caveat: it is
also the only window whose news was retrieved at run time rather than from a
frozen archive, the setting in which post-cutoff material has been found
leaking through~\citep{ellahib2026}. The gap never
closes: with news in hand, every model still sorts worse than the market. What
these numbers bound is the value of our news (at most three archived articles, on
the minority of rows carrying any), not of information in general; a market
watching lineups, injuries and closing lines has far more.

The gap is several times wider on non-sports rows, so the sports concentration
does not produce it; the models capture a smaller share of what is available on
non-sports than on sports (Appendix~\ref{app:nonsports}). The size of the
deficit depends strongly on forecast horizon, with every model agreeing on the
worst band within a window, but which end of the horizon hurts reverses between
\winB and \winC (Appendix~\ref{app:horizon}).

\mGptFiveFive, one of the two most recently released models, has the highest
resolution in the study and is still short of the market with both intervals
clear of zero; its same-day peer \mDeepSeekVFourPro does not match it
(Appendix~\ref{app:newest}).

\subsection{Sorting, not calibration}
\label{sec:results-sorting}

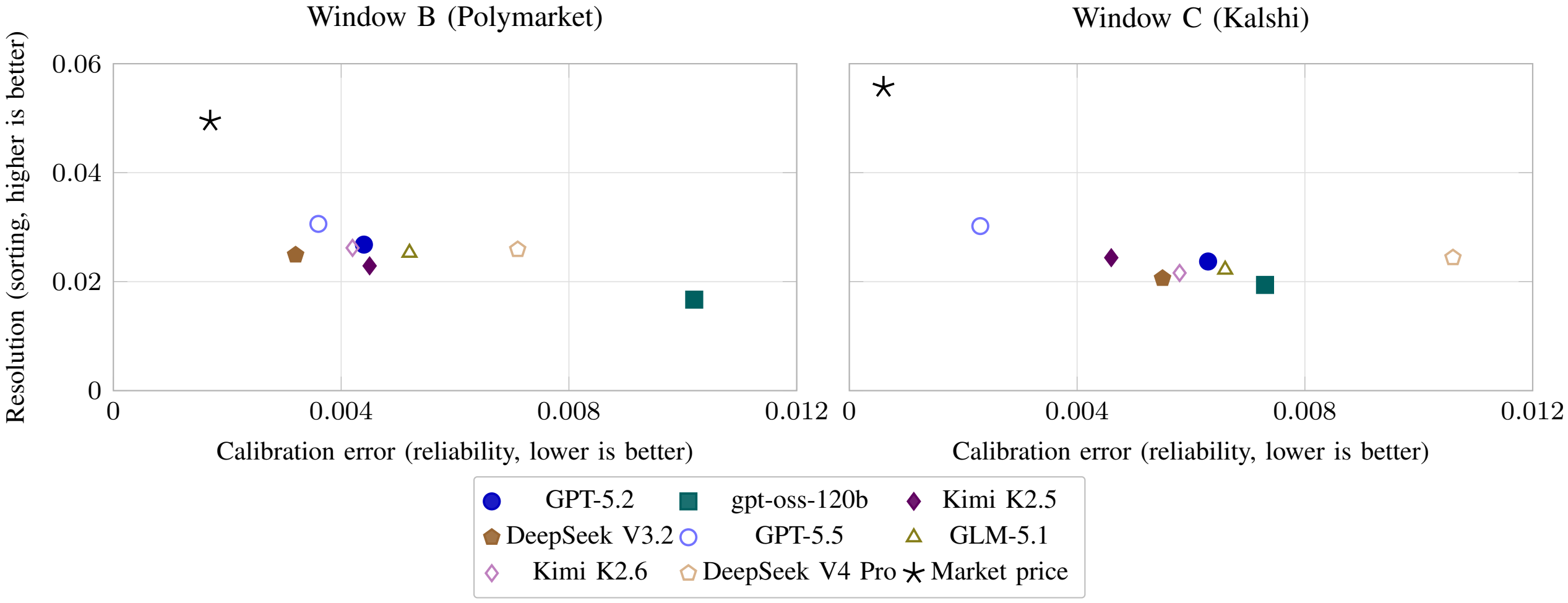
\begin{figure*}[!tbp]
\centering
\begin{tikzpicture}
\begin{groupplot}[
  paperaxis,
  group style={group size=2 by 1, horizontal sep=16pt},
  width=0.49\linewidth, height=0.28\linewidth,
  xmin=0, xmax=0.012, ymin=0, ymax=0.06,
  xtick={0,0.004,0.008,0.012}, ytick={0,0.02,0.04,0.06},
  scaled ticks=false,
  xticklabel style={/pgf/number format/fixed, /pgf/number format/precision=3},
  yticklabel style={/pgf/number format/fixed, /pgf/number format/precision=2},
  xlabel={Calibration error (reliability, lower is better)},
  grid=major,
  legend columns=3,
]
\nextgroupplot[title={\winB (\polymarket)}, ylabel={Resolution (sorting, higher is better)}, legend to name=legFb,]
\addplot[mdl/gpt-5.2, forget plot, only marks, papermark] coordinates {(0.0044,0.0268)};
\addplot[mdl/gpt-oss-120b, forget plot, only marks, papermark] coordinates {(0.0102,0.0167)};
\addplot[mdl/kimi-k2.5, forget plot, only marks, papermark] coordinates {(0.0045,0.0229)};
\addplot[mdl/deepseek-v3.2, forget plot, only marks, papermark] coordinates {(0.0032,0.0249)};
\addplot[mdl/gpt-5.5, forget plot, only marks, papermark] coordinates {(0.0036,0.0306)};
\addplot[mdl/glm-5.1, forget plot, only marks, papermark] coordinates {(0.0052,0.0253)};
\addplot[mdl/kimi-k2.6, forget plot, only marks, papermark] coordinates {(0.0042,0.0262)};
\addplot[mdl/deepseek-v4-pro, forget plot, only marks, papermark] coordinates {(0.0071,0.0259)};
\addplot[mdl/market, forget plot, only marks, mark size=3.4pt] coordinates {(0.0017,0.0495)};
\addlegendimage{mdl/gpt-5.2, only marks, papermark}\addlegendentry{\mGptFiveTwo}
\addlegendimage{mdl/gpt-oss-120b, only marks, papermark}\addlegendentry{\mGptOss}
\addlegendimage{mdl/kimi-k2.5, only marks, papermark}\addlegendentry{\mKimiKTwoFive}
\addlegendimage{mdl/deepseek-v3.2, only marks, papermark}\addlegendentry{\mDeepSeekVThreeTwo}
\addlegendimage{mdl/gpt-5.5, only marks, papermark}\addlegendentry{\mGptFiveFive}
\addlegendimage{mdl/glm-5.1, only marks, papermark}\addlegendentry{\mGlmFiveOne}
\addlegendimage{mdl/kimi-k2.6, only marks, papermark}\addlegendentry{\mKimiKTwoSix}
\addlegendimage{mdl/deepseek-v4-pro, only marks, papermark}\addlegendentry{\mDeepSeekVFourPro}
\addlegendimage{mdl/market, only marks, mark size=3.4pt}\addlegendentry{Market price}
\nextgroupplot[title={\winC (\kalshi)}, yticklabels={},]
\addplot[mdl/gpt-5.2, forget plot, only marks, papermark] coordinates {(0.0063,0.0237)};
\addplot[mdl/gpt-oss-120b, forget plot, only marks, papermark] coordinates {(0.0073,0.0194)};
\addplot[mdl/kimi-k2.5, forget plot, only marks, papermark] coordinates {(0.0046,0.0244)};
\addplot[mdl/deepseek-v3.2, forget plot, only marks, papermark] coordinates {(0.0055,0.0206)};
\addplot[mdl/gpt-5.5, forget plot, only marks, papermark] coordinates {(0.0023,0.0302)};
\addplot[mdl/glm-5.1, forget plot, only marks, papermark] coordinates {(0.0066,0.0222)};
\addplot[mdl/kimi-k2.6, forget plot, only marks, papermark] coordinates {(0.0058,0.0216)};
\addplot[mdl/deepseek-v4-pro, forget plot, only marks, papermark] coordinates {(0.0106,0.0244)};
\addplot[mdl/market, forget plot, only marks, mark size=3.4pt] coordinates {(0.0006,0.0557)};

\end{groupplot}
\end{tikzpicture}

\pgfplotslegendfromname{legFb}
\caption{The gap is sorting, not calibration. Each point is one forecaster's calibration error
(across, lower is better) against its resolution (up, higher is better). Ten probability bins;
the bin-free decomposition gives the same picture. Test split of the primary set.}
\label{fig:sorting}
\end{figure*}

Splitting those Brier scores with Equation~\eqref{eq:murphy} locates the gap.
Figure~\ref{fig:sorting} plots calibration error against resolution: the models
cluster near the market horizontally and far beneath it vertically.

Their reliability runs from 0.0032 to 0.0102 on \winB and from 0.0023 to 0.0106
on \winC, against 0.0017 and 0.0006 for the market. The models are worse here
too, but the quantities are small on both sides, and reliability is a minor part
of the shortfall, not its source.

On the sorting axis the models are not close. Resolution runs from 0.0167 to
0.0306 on \winB and from 0.0194 to 0.0302 on \winC, against 0.050 and 0.056 for
the market, and the market-minus-model
difference is clear of zero for all sixteen model-window pairs ($+0.019$ to
$+0.033$ on \winB, $+0.026$ to $+0.036$ on \winC). By isotonic regression,
resolution accounts for 87 to 99 per cent of each model's Brier gap on \winA, 82
to 97 per cent on \winB and 79 to 95 per cent on \winC. The ten-bin decomposition agrees at 79 to 94 per cent on
\winB and 76 to 94 per cent on \winC; the bin-free figure avoids the within-bin
bias that equal-width bins introduce when the two sides' answers cluster
differently. The pattern holds within both halves of the sample but is weaker on
non-sports rows, where the gap per row is widest: there resolution carries 73 to
90 per cent of the shortfall on \winB and 59 to 89 per cent on \winC, and a
cross-fitted rescaling recovers up to 30 and 42 per cent
(Appendix~\ref{app:nonsports}).

\begin{figure*}[!tbp]
\centering
\begin{tikzpicture}
\begin{groupplot}[
  paperaxis,
  group style={group size=2 by 1, horizontal sep=6pt},
  width=0.5\linewidth, height=0.27\linewidth,
  xmin=0.4, xmax=8.6, xtick={1,2,3,4,5,6,7,8},
  xticklabels={{\mGptFiveTwo},{\mGptOss},{\mKimiKTwoFive},{\mDeepSeekVThreeTwo},{\mGptFiveFive},{\mGlmFiveOne},{\mKimiKTwoSix},{\mDeepSeekVFourPro}},
  xticklabel style={rotate=40, anchor=north east, font=\scriptsize},
  ymin=-25, ymax=105, ytick={0,25,50,75,100},
  yticklabel style={/pgf/number format/fixed},
  yticklabel={\pgfmathprintnumber{\tick}\%},
  ymajorgrids, scaled ticks=false,
  legend columns=1,
]
\nextgroupplot[title={\winB (\polymarket)}, ylabel={Share of the Brier gap that rescaling removes}, legend to name=legFf,]
\addplot[papermark, mark=*, color=black, forget plot, only marks] coordinates {(0.76,7.0) (1.76,16.1) (2.76,7.5) (3.76,2.6) (4.76,4.8) (5.76,5.3) (6.76,5.1) (7.76,1.7)};
\addplot[papermark, mark=square, color=black!65, forget plot, only marks] coordinates {(1.00,5.5) (2.00,16.4) (3.00,3.7) (4.00,2.7) (5.00,0.6) (6.00,7.1) (7.00,4.8) (8.00,13.7)};
\addplot[papermark, mark=triangle, color=black!65, forget plot, only marks] coordinates {(1.24,11.6) (2.24,14.9) (3.24,7.5) (4.24,-4.5) (5.24,0.9) (6.24,10.8) (7.24,0.4) (8.24,19.0)};
\addplot[gray!60, line width=0.4pt, forget plot] coordinates {(0.4,0) (8.6,0)};
\addplot[gray!70, dashed, line width=0.6pt, forget plot] coordinates {(0.4,100) (8.6,100)};
\node[font=\scriptsize, anchor=north east, text=black!70] at (axis cs:8.6,98) {gap fully closed};
\addlegendimage{papermark, mark=*, color=black}\addlegendentry{Platt, fit on the calibration split, scored on the test split}
\addlegendimage{papermark, mark=square, color=black!65}\addlegendentry{Platt, cross-fitted over all rows}
\addlegendimage{papermark, mark=triangle, color=black!65}\addlegendentry{Isotonic, cross-fitted over all rows}
\nextgroupplot[title={\winC (\kalshi)}, yticklabels={},]
\addplot[papermark, mark=*, color=black, forget plot, only marks] coordinates {(0.76,12.5) (1.76,13.1) (2.76,9.3) (3.76,8.2) (4.76,5.7) (5.76,12.7) (6.76,11.7) (7.76,17.9)};
\addplot[papermark, mark=square, color=black!65, forget plot, only marks] coordinates {(1.00,10.4) (2.00,11.5) (3.00,7.6) (4.00,5.7) (5.00,4.9) (6.00,11.8) (7.00,9.4) (8.00,15.2)};
\addplot[papermark, mark=triangle, color=black!65, forget plot, only marks] coordinates {(1.24,12.8) (2.24,8.8) (3.24,3.7) (4.24,5.6) (5.24,3.4) (6.24,9.5) (7.24,6.7) (8.24,20.2)};
\addplot[gray!60, line width=0.4pt, forget plot] coordinates {(0.4,0) (8.6,0)};
\addplot[gray!70, dashed, line width=0.6pt, forget plot] coordinates {(0.4,100) (8.6,100)};
\node[font=\scriptsize, anchor=north east, text=black!70] at (axis cs:8.6,98) {gap fully closed};

\end{groupplot}
\end{tikzpicture}

\pgfplotslegendfromname{legFf}
\caption{Rescaling cannot close the gap. Each point is the share of one model's Brier
shortfall removed by an after-the-fact rescaling. Row sets differ by series: the single-split
maps are fitted on the calibration split and scored on the test split, while the two
cross-fitted series score every row. This is the one analysis not reported on the test split
alone; cross-fitting admits no alternative. \winA is not shown: slopes above one, recovery between $-9$ and $+2$ per cent
(single split) and between $-14$ and $+14$ per cent (cross-fitted).}
\label{fig:recalibration}
\end{figure*}
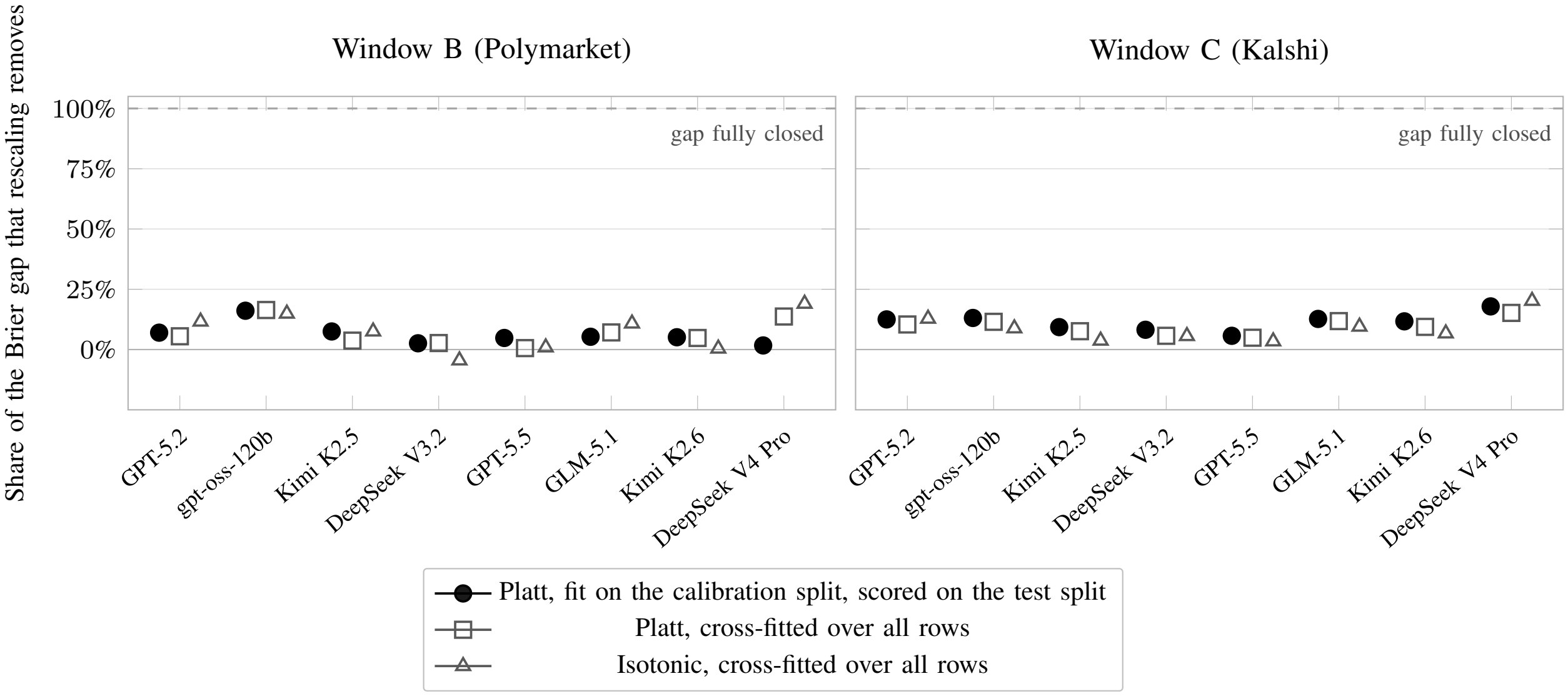

Recalibration is a second view of the same fact, not an independent test, since
reliability is roughly what rescaling can recover (Figure~\ref{fig:recalibration}). The Platt
map recovers 2 to 16 per cent of the gap on \winB and 6 to 18 per cent on \winC;
cross-fitted Platt recovers 1 to 16 per cent and 5 to 15 per cent; a monotone
step function reaches at best 19 and 20 per cent. Four fifths or more is beyond
any monotone rescaling, which cannot reorder forecasts, and it is the ordering
that is wrong. On \winA the fitted maps have slopes above one and recover between
$-9$ and $+2$ per cent. Redrawing the calibration split to keep every event on
one side does not raise recovery (Appendix~\ref{app:splitcheck}).

The Platt slopes (of the recalibration map, not of the fit to the price) on
\winB and \winC are all below one (0.28 to 0.73 on \winB,
0.41 to 0.84 on \winC), meaning the right correction is to pull each forecast
\emph{in}, toward the map's own centre. Yet Figure~\ref{fig:forecast-vs-price} shows the
models answering 0.55 where the crowd says 0.85 and 85 per cent of such rows
resolve Yes. Both are true, of different things: the models are overconfident in
their own noisy ordering (their spread is wider than their ability to
discriminate justifies) and underconfident relative to the market's better
ordering. That reliability comes out small is not evidence of good calibration:
it is a squared quantity set against a resolution gap several times larger, the
worst-calibrated forecasts sit in the sparse tails, and ten bins hide
disagreement inside a bin. Splitting each bin by whether the market priced the
row above or below it raises the measured value three- to fivefold
(Appendix~\ref{app:relsmall}).

Figure~\ref{fig:forecast-vs-price} shows what this means in practice. A
calibrated model's 0.55 is right on average, but the rows behind it can mix
markets the crowd prices at 0.85 with markets it prices at 0.40. The model's 0.55
is honest about the average and silent about the difference, and it is the
difference the Brier score pays for.

\subsection{Losses sit where a model contradicts the crowd}
\label{sec:results-crowd}

If the models sort poorly, the damage should sit where a model disagrees with the
crowd. Table~\ref{tab:crowd} splits every row by direction. Rows leaning with
the crowd cost little, at a Brier edge of $+0.005$ on \winA, $-0.003$ on \winB
and $-0.011$ on \winC; rows leaning against sit far below, at $-0.038$, $-0.046$
and $-0.052$, and carry 110, 96 and 91 per cent of the net accuracy deficit (over
100 on \winA because there the with-the-crowd rows favour the models). That much
follows from shrinkage alone: the against category is 53, 60 and 66 per cent of
rows, and 66.8, 69.0 and 60.4 per cent of it is the model favouring the market's
outcome with less confidence. The loss sits where the model favours the other
outcome: those rows are 18, 18 and 26 per cent of all rows, score $-0.084$,
$-0.121$ and $-0.104$ against the market, and carry about 80, 78 and 72 per cent
of the net deficit (Appendix~\ref{app:againstdetail}).

In money the models systematically buy longshots~\citep{snowberg2010}:
against-the-crowd trades buy at 0.28 to 0.31 and win 27 to 29 per cent of the
time, returning $-0.172$ per dollar on \winA and $-0.124$ on \winC. On \winB the
money half is not conclusive: neither group's interval excludes zero, though the
accuracy half is clear on all three windows. Fees are about three quarters of
the trading loss on \winB and two fifths on \winC; on \winA, where fees were
close to nothing, the loss is mispricing (Appendix~\ref{app:feesensitivity}).

Figure~\ref{fig:forecast-vs-price} shows where the disagreement lives. In the
highest price band the crowd says 0.846 on \winB and 0.843 on \winC and about 85
per cent of those markets do resolve Yes; the models answer 0.490 to 0.637 and
0.546 to 0.670. Each model's forecast fitted against the price has a slope on the price well below one
(roster mean 0.57 on \winB; individual slopes 0.45 to 0.65), and its fixed point
sits near the window's base rate. The Yes side costs $+0.192$ Brier
on \winA, $+0.082$ on \winB and $+0.075$ on \winC more than the No side, the
pooled interval above zero on each window (Figure~\ref{fig:forecast-vs-price}).

News does not fix this. Scored directly, it is worth $-0.001$ to $+0.017$
in Brier (Appendix~\ref{app:memory}). A toward/away split of the news effect
appears large, but a random-direction placebo reproduces 99 per cent of it on
\winB and 102 per cent on \winC, and overshoots it on \winA: because the price predicts the outcome, any move
landing closer to it scores better whether or not it carried information.

\begin{table*}[!tbp]
\centering
\caption{Leaning with or against the crowd. Rows where the market sits at exactly 0.5, or the
model exactly at the price, have no direction and are in neither group, so shares do not sum
to 100\%; they still count in the net deficit quoted in the text, which is why shares
recomputed from this table alone differ slightly on \winA. Brier edge is the market's score
minus the model's. All models pooled, test split of the primary set; brackets are 95\%
event-resampling ranges. Return averages each trade's own return after fees, so it is not
win share over price paid.}
\label{tab:crowd}
\begingroup\footnotesize\setlength{\tabcolsep}{3pt}%
\begin{tabular}{@{}llrrllrr@{}}
\toprule
Window & Model leans & Rows & Share & Brier edge & Return per \$1 & Price paid & Win share \\
\midrule
A & With & 2{,}236 & 45\% & +0.005 {\scriptsize[$-$0.003, +0.012]} & $-$0.003 {\scriptsize[$-$0.069, +0.053]} & .710 & .707 \\
 & Against & 2{,}627 & 53\% & $-$0.038 {\scriptsize[$-$0.060, $-$0.017]} & $-$0.172 {\scriptsize[$-$0.309, $-$0.017]} & .294 & .267 \\
\addlinespace
B & With & 4{,}536 & 38\% & $-$0.003 {\scriptsize[$-$0.010, +0.004]} & +0.017 {\scriptsize[$-$0.035, +0.069]} & .695 & .716 \\
 & Against & 7{,}051 & 60\% & $-$0.046 {\scriptsize[$-$0.060, $-$0.033]} & $-$0.060 {\scriptsize[$-$0.173, +0.064]} & .282 & .288 \\
\addlinespace
C & With & 5{,}322 & 31\% & $-$0.011 {\scriptsize[$-$0.018, $-$0.004]} & $-$0.043 {\scriptsize[$-$0.094, +0.001]} & .712 & .700 \\
 & Against & 11{,}356 & 66\% & $-$0.052 {\scriptsize[$-$0.062, $-$0.042]} & $-$0.124 {\scriptsize[$-$0.218, $-$0.034]} & .305 & .287 \\
\bottomrule
\end{tabular}
\endgroup

\end{table*}

\subsection{Correlated errors}
\label{sec:results-correlated}

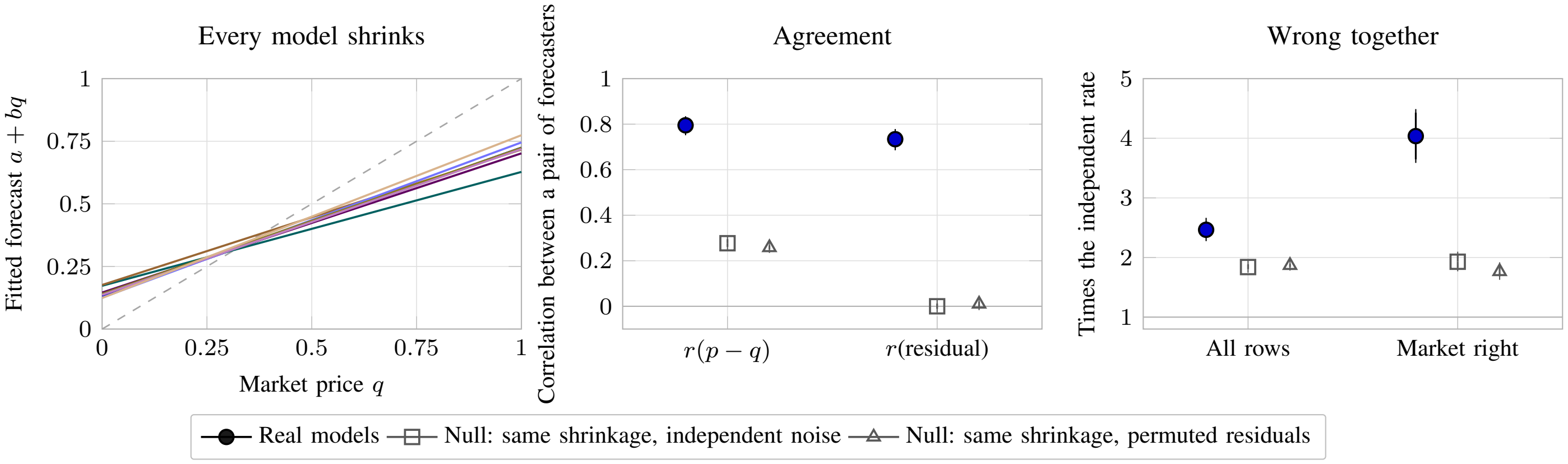
\begin{figure*}[!tbp]
\centering
\begin{tikzpicture}
\begin{groupplot}[
  paperaxis,
  group style={group size=3 by 1, horizontal sep=34pt},
  width=0.36\linewidth, height=0.25\linewidth,
  grid=major,
  scaled ticks=false,
]
\nextgroupplot[title={Every model shrinks},
  xmin=0, xmax=1, ymin=0, ymax=1,
  xtick={0,0.25,0.5,0.75,1}, ytick={0,0.25,0.5,0.75,1},
  xlabel={Market price $q$}, ylabel={Fitted forecast $a + bq$},
  xticklabel style={/pgf/number format/fixed, /pgf/number format/precision=2},
  yticklabel style={/pgf/number format/fixed, /pgf/number format/precision=2},
  legend to name=legFe, legend columns=3,
]
\addplot[gray!70, dashed, line width=0.5pt, forget plot] coordinates {(0,0) (1,1)};
\addplot[mdl/gpt-5.2, forget plot, line width=0.7pt, mark=none] coordinates {(0,0.1322) (1,0.7246)};
\addplot[mdl/gpt-oss-120b, forget plot, line width=0.7pt, mark=none] coordinates {(0,0.1728) (1,0.6275)};
\addplot[mdl/kimi-k2.5, forget plot, line width=0.7pt, mark=none] coordinates {(0,0.1458) (1,0.7017)};
\addplot[mdl/deepseek-v3.2, forget plot, line width=0.7pt, mark=none] coordinates {(0,0.1761) (1,0.7167)};
\addplot[mdl/gpt-5.5, forget plot, line width=0.7pt, mark=none] coordinates {(0,0.1254) (1,0.7453)};
\addplot[mdl/glm-5.1, forget plot, line width=0.7pt, mark=none] coordinates {(0,0.1407) (1,0.7238)};
\addplot[mdl/kimi-k2.6, forget plot, line width=0.7pt, mark=none] coordinates {(0,0.1364) (1,0.7187)};
\addplot[mdl/deepseek-v4-pro, forget plot, line width=0.7pt, mark=none] coordinates {(0,0.1240) (1,0.7741)};
\addlegendimage{papermark, mark=*, color=black}\addlegendentry{Real models}
\addlegendimage{papermark, mark=square, color=black!65}\addlegendentry{Null: same shrinkage, independent noise}
\addlegendimage{papermark, mark=triangle, color=black!65}\addlegendentry{Null: same shrinkage, permuted residuals}
\nextgroupplot[title={Agreement},
  xmin=0.5, xmax=2.5, xtick={1,2}, xticklabels={{$r(p-q)$},{$r$(residual)}},
  ymin=-0.1, ymax=1.0, ytick={0,0.2,0.4,0.6,0.8,1.0},
  ylabel={Correlation between a pair of forecasters},
  yticklabel style={/pgf/number format/fixed, /pgf/number format/precision=1},
]
\addplot[gray!60, line width=0.4pt, forget plot] coordinates {(0.5,0) (2.5,0)};
\addplot+[papermark, mark=*, color=black, forget plot, only marks, error bars/.cd, y dir=both, y explicit, error bar style={line width=0.6pt}, error mark options={mark size=1.2pt}] coordinates {(0.80,0.7950) +- (0,0) -= (0,0.0280) += (0,0.0240) (1.80,0.7340) +- (0,0) -= (0,0.0330) += (0,0.0290)};
\addplot+[papermark, mark=square, color=black!65, forget plot, only marks, error bars/.cd, y dir=both, y explicit, error bar style={line width=0.6pt}, error mark options={mark size=1.2pt}] coordinates {(1.00,0.2770) +- (0,0) -= (0,0.0160) += (0,0.0180) (2.00,0.0000) +- (0,0) -= (0,0.0110) += (0,0.0120)};
\addplot+[papermark, mark=triangle, color=black!65, forget plot, only marks, error bars/.cd, y dir=both, y explicit, error bar style={line width=0.6pt}, error mark options={mark size=1.2pt}] coordinates {(1.20,0.2580) +- (0,0) -= (0,0.0080) += (0,0.0100) (2.20,0.0100) +- (0,0) -= (0,0.0110) += (0,0.0110)};
\nextgroupplot[title={Wrong together},
  xmin=0.5, xmax=2.5, xtick={1,2}, xticklabels={{All rows},{Market right}},
  ymin=0.8, ymax=5.0, ytick={1,2,3,4,5},
  ylabel={Times the independent rate},
]
\addplot[gray!60, line width=0.4pt, forget plot] coordinates {(0.5,1) (2.5,1)};
\addplot+[papermark, mark=*, color=black, forget plot, only marks, error bars/.cd, y dir=both, y explicit, error bar style={line width=0.6pt}, error mark options={mark size=1.2pt}] coordinates {(0.80,2.4650) +- (0,0) -= (0,0.1300) += (0,0.1400) (1.80,4.0360) +- (0,0) -= (0,0.3890) += (0,0.3930)};
\addplot+[papermark, mark=square, color=black!65, forget plot, only marks, error bars/.cd, y dir=both, y explicit, error bar style={line width=0.6pt}, error mark options={mark size=1.2pt}] coordinates {(1.00,1.8400) +- (0,0) -= (0,0.0340) += (0,0.0460) (2.00,1.9290) +- (0,0) -= (0,0.1000) += (0,0.1080)};
\addplot+[papermark, mark=triangle, color=black!65, forget plot, only marks, error bars/.cd, y dir=both, y explicit, error bar style={line width=0.6pt}, error mark options={mark size=1.2pt}] coordinates {(1.20,1.8680) +- (0,0) -= (0,0.0270) += (0,0.0250) (2.20,1.7650) +- (0,0) -= (0,0.0790) += (0,0.0940)};
\end{groupplot}
\end{tikzpicture}

\pgfplotslegendfromname{legFe}
\caption{Shared shrinkage does not account for the agreement. Left: fitted $p = a + bq$ for
each model on \winB; every slope is below one. Middle and right: simulated forecasters
carrying each model's fitted $a$, $b$ and residual spread but independent noise agree on
departures at 0.26 to 0.28 on this window (0.23 to 0.28 across all three) and on residuals at
essentially zero, by construction; the real models reach $r(p-q)=0.795$, residual $r=0.734$ and a
wrong-together ratio of 2.47. Real values carry 95\% event-bootstrap intervals (1,000 resamples, shrinkage
refitted inside each); simulated ranges are 2.5th--97.5th percentiles over 400 draws. Test
split, rows every model forecast.}
\label{fig:shrinkage-null}
\end{figure*}

The models do not fail independently. Simulated forecasters that shrink as hard
but share nothing else correlate at only 0.23 to 0.28 in departures from the
price; the real departure correlations are 0.801 on \winA, 0.795 on \winB and
0.775 on \winC (Figure~\ref{fig:correlated} in Appendix~\ref{app:pairdetail}).
Removing each model's own shrinkage and correlating what is left gives 0.750,
0.734 and 0.708, against a simulated value near zero
(Figure~\ref{fig:shrinkage-null}).

That last comparison is weaker than it looks: the simulated forecasters are built
with independent noise, so their residual correlation is near zero by
construction. The comparison worth making is against explanations that do not
require shared judgment. Every model saw the same question and the same news, so
agreement might reflect a common brief. Adding the row's observable features to
the fit (sports flag, topic, horizon, price band, news indicator) barely moves it:
0.711, 0.726 and 0.695, a fall of about five per cent at most. Adding a per-event
intercept, which absorbs everything the markets of one event share whether
measured or not, gives 0.747, 0.662 and 0.694 on the 942, 475 and 511 rows that
belong to events with more than one market. Those rows are not the full test
split, so the comparison that matters is against themselves: price alone gives
0.785, 0.701 and 0.714 on the same rows, so the event intercept removes about
0.04, 0.04 and 0.02. Neither the observable characteristics nor the event itself
accounts for this residual agreement, though neither would capture a shock
specific to one market
at the forecast moment.

A remaining explanation is shared missing information: the price carries facts
no model was given, and forecasters missing the same facts miss the same way. On
news-bearing rows asked with and without the news, adding it lowers the
residual correlation by 0.047, 0.055 and 0.036, clear of zero on \winA and
\winB, but not clearly through what the models share: on \winA each model's own
spread widens while the shared part does not fall, and on \winB and \winC the
shared part falls but not clearly (Appendix~\ref{app:newsagree}). News cannot
carry line-ups or injuries, and the design cannot separate what remains from
shared training or the shared prompt, which we did not vary
(Section~\ref{sec:limitations}). Forecasters given identical inputs
would agree strongly even if each reasoned perfectly, so the result shows that
the models are not independent opinions, not that they share judgment.

A second measure counts how often two models land on the same incorrect side of
even money. On rows the market itself got right, pairs miss together 4.3, 4.0 and
2.7 times the independent rate, against a shrinkage null of 2.0 to 2.2, 1.8 to
1.9 and 1.4 to 1.5; nulls that also share each row's features, or the event,
stay below the real ratio (Appendix~\ref{app:wrongtogether}).

Same-developer pairs sit at both ends of the range, the tightest (\mKimiKTwoFive
with \mKimiKTwoSix, 0.910 on \winB) and the loosest (\mGptFiveFive with \mGptOss,
0.626 on \winC); with only three developers fielding more than one model we
draw no conclusion
(Appendix~\ref{app:pairdetail}).

That the models agree also decides what combining them can do. The arithmetic
mean of all eight ties the best single model on \winB (Brier 0.2077 against
0.2076, both on the rows every model forecast, which is why they differ slightly
from Table~\ref{tab:absolute}) and is worse on \winC (0.2148 against 0.2117);
the best single model is the same whether picked on the test rows or the
calibration split.
Learned weights help but not enough: non-negative least squares with an intercept, cross-fitted by event, reaches
$-0.0111$, $-0.0208$ and $-0.0261$ against the market on the same rows, an
improvement of 0.0018, 0.0010 and 0.0012 on the best single model there, a small fraction of the width of that model's
own interval. Every interval still lies below zero.
The extremizing factor~\citep{baron2014,satopaa2016} is 1.15 on \winA,
0.75 on \winB and 0.85 on \winC: on the two eight-model windows the data asks
for the pooled forecast to be pulled toward even money rather than away from it.

\subsection{Depth: no effect in returns, some in accuracy}
\label{sec:results-depth}

If thin books hurt the models, losses should be largest where the book is
thinnest. In returns they are not:
the thin-minus-deep return gap is $-0.018$ on \winB and $+0.004$ on \winC, both
intervals spanning zero by a wide margin, no individual model's gap clears zero,
and regressing return on log depth gives no trend clear of zero. In accuracy the
pattern is different. The models' Brier deficit shrinks as the book deepens: its slope on
log depth is $+0.0075$ on \winB and $+0.0072$ on \winC, both intervals above
zero, and the thin-minus-deep gap is $-0.021$ on \winB, its interval including zero, and $-0.027$ on \winC, clear of it. Holding price band or horizon
fixed keeps the slope clear of zero on \winC but not on \winB, and \winA shows no
depth pattern in either measure. Returns are far noisier than Brier scores, so
the two need not agree.

\section{Limitations}
\label{sec:limitations}

These are ordered by how much they could move a conclusion.

\textbf{1. The memorisation check could not be validated.} Protection against a
model recalling an outcome rests on the release-date rule and the memory probe.
A model released long after \winA settled (\mbox{GLM-5.3 Flash}, 26 August
2026) was flagged at 1.4 per cent on 500 \winA rows, less than the 1.6 to 3.4
per cent for the eligible models on the same rows. The probe is therefore a
filter of unknown power, and the leakage argument rests on release dates alone
(Appendix~\ref{app:memory}).

\textbf{2. Short, sports-heavy windows.} Sports make up 82, 73 and 81 per cent
of primary rows, and our findings may not transfer to slower political or
macroeconomic questions. The gap is larger on non-sports rows
(Appendix~\ref{app:nonsports}), so the sports concentration is not what produces
it; but the non-sports evidence is thin.

\textbf{3. One prompt, one sample, and what that means.} Every model answered one
prompt once, at temperature 0 where the host accepted it. We did not vary the prompt
wording, so the measured agreement may overstate what would
remain under varied prompts: we can say the models move together given a common
question but cannot separate shared judgment from shared phrasing. The
same-developer comparison does not settle it either way, for the reasons
Section~\ref{sec:results-correlated} gives. Nor can we say how much of each
model's noise is specific to the one wording and draw it got; we did not average over
prompt variants or repeated samples.

\textbf{4. Thinking budgets are not comparable.} At the 1{,}000-token cap sit
99 per cent of \mKimiKTwoFive's and \mKimiKTwoSix's rows, 86 to 92 per cent of
\mDeepSeekVThreeTwo's and 46 to 50 per cent of \mDeepSeekVFourPro's (its median
over the whole run, primary and non-primary rows together, sits at the cap in
Table~\ref{tab:roster}), so we cannot say
what they would do uncapped. The model-versus-market comparison does not depend
on cross-model comparability, but a capped model might do better uncapped.

\textbf{5. Hosts and numeric precision differ.} Open-weight models are served at
whatever precision the host offers, including int4 for \mKimiKTwoFive, and one
host truncated \mDeepSeekVFourPro's output at 3{,}000 tokens. A differently
served copy might score differently.

\textbf{6. Question text on \winB and \winC was captured after settlement.}
Exchanges can edit text after listing, so equality with what a trader saw is
assumed, not verified. \winA's text is verified, being captured live. Had an
exchange clarified a rule mid-life, our models would have seen the clarified
version and the crowd would not, which favours the models.

\textbf{7. The news arm rests on few rows.} Only 1{,}434, 563 and 752 primary
rows carry news, and the analyses run on the test-split share of those.

\textbf{8. The price is not a certified probability, and the midpoint is not
executable.} The accuracy comparison is against the midpoint of the best bid and
ask, a standard summary but not a price anyone can trade at; the trading
simulation fills at the quoted bid and ask with fees charged, and the two should
not be read as the same exercise. The price bounds the mean belief only
within an interval, wide except near even money~\citep{manski2006}, though in
practice prices are usually close to mean beliefs~\citep{wolfers2006}. Our
claims are about the price as a forecast; a reader who wants ``collective human
belief beats the models'' needs the extra assumption.

\textbf{9. The prompt is price-blind.} Our results say nothing about how a model
would trade with the price in view.

\textbf{10. Trading is simulated from a snapshot.} There is no queue position,
price impact, partial fill or later opportunity to trade, so returns are an
optimistic bound. This matters most for the against-the-crowd rows where the
losses are largest.

\textbf{11. \winC cannot be fully reproduced from the release.} \kalshi's terms do
not permit redistributing market data, so \winC ships as identifiers and model
outputs only.

\textbf{12. No non-LLM sports baseline.} We have not run a simple non-LLM
baseline on the sports rows, which would bound how much of the market's advantage
needs no language model.

\section{Conclusion}
\label{sec:conclusion}

On two venues, over three short windows of mostly sports markets, with live
books required on two of them, models that never saw a price, and a roster
restricted to versions published before the outcomes they forecast, the market was more accurate than every model we
scored. The gap is sorting rather than calibration: resolution accounts for 79 to 99
per cent of it (bin-free), and refitting each model's probability scale on held-out data
leaves most of it standing, even on the non-sports rows where calibration
matters most. Part of the gap is information, but news never closes it and the
effect is individually significant on only one window. The models err together beyond what their fitted lines to the price or a row's observable features explain; supplying news lowers that agreement only slightly. In
accuracy, though not in returns, the models' deficit shrinks as books deepen,
clearly on one window and less robustly on another.

Because it is a resolution gap, better calibration will help little outside non-sports
rows; the models would have to discriminate better, not report better. And
because the errors are shared, no combination of the models reached the market: equal-weight averaging ties or trails
the best single model, the extremizing factor fitted on held-out data is below
one on both eight-model windows, and cross-fitted learned weights gain at most about 0.002 in Brier over the best single model, still clearly short of the price. At these thinking budgets \mGptFiveFive sorts best, yet clearly trails the market and errs with the rest.

We are cautious about markets that admit AI traders: our models never saw a
price, so we cannot say how they would behave inside one. The correlated-error
result establishes a precondition for that concern, not the concern itself: under
this protocol the signals these models produce are common to them, whether from
shared ignorance or shared judgment, so a market drawing on many of them may be
drawing on fewer independent opinions than the count
suggests~\citep{kleinberg2021}.

\balance
\clearpage
\bibliographystyle{IEEEtranN}
\bibliography{references}

\clearpage
\nobalance
\raggedbottom
\small
\captionsetup{font=footnotesize}
\appendices
\section{Absolute scores}
\label{app:absolute}
The main text reports differences, because the level of a Brier score is set by
how hard a window's questions happened to be. Table~\ref{tab:absolute} gives
the levels themselves, so readers need not reconstruct them. Uncertainty (the
score of a forecaster who answers the window's base rate on every row) is a
property of the outcomes, so it is the same for everyone in a window and appears
in the heading. Skill is the share of that forecaster's error removed.

The constant forecasters are included to make the scale legible, not because
they are contenders. Answering Yes on every row scores worse than the
base rate by a factor of two or more, and answering 0.5 on every row scores
worse than the base rate on all three windows. Beating them is not evidence of
judgment; the informative comparisons are with the market and the shrunk market.

The shrunk market is a linear, and so monotone, compression of the price. Applied
to the price it is pure calibration loss, yet it reproduces 24 to 52 per cent of
the models' shortfall while calibration explains much less of it. The two fit
together: a calibrated forecaster that knows less than the market also varies
less than the price, and in that forecaster the compression is lost resolution,
not miscalibration.

\begin{table*}[!tbp]
\centering
\caption{Absolute scores on the test split of the primary set. Brier and
reliability are lower-is-better; resolution and skill are higher-is-better. Constant
forecasters have no resolution by construction and their reliability is not comparable
with a varying forecaster's, so those cells are left blank. Reliability minus resolution plus
uncertainty differs from Brier by up to 0.002, the within-bin term that ten bins leave
out~\citep{stephenson2008}. The market rows average the market's score over every model's
rows stacked together, so they differ in the fourth decimal from the market score behind any
one model's Brier edge, which is computed row by row on that model's own rows. The Brier edge (market minus model, on each model's own rows) and the
market-minus-model resolution carry 95\% event-resampling ranges.}
\label{tab:absolute}
\begingroup\footnotesize\setlength{\tabcolsep}{5pt}%
\begin{tabular}{@{}lrrlrrlr@{}}
\toprule
Forecaster & Rows & Brier & Brier edge & REL & RES & Market minus model RES & Skill \\
\midrule
\multicolumn{8}{@{}l}{\textbf{\winA} (uncertainty 0.2317, Yes base rate 0.365)}\\[1pt]
\mGptFiveTwo & 1{,}248 & 0.2007 & $-$0.0153 {\scriptsize[$-$0.0265, $-$0.0051]} & 0.0051 & 0.0352 & +0.013 {\scriptsize[+0.003, +0.024]} & +0.134 \\
\mGptOss & 1{,}248 & 0.2159 & $-$0.0305 {\scriptsize[$-$0.0449, $-$0.0162]} & 0.0074 & 0.0214 & +0.027 {\scriptsize[+0.015, +0.040]} & +0.068 \\
\mKimiKTwoFive & 1{,}237 & 0.1990 & $-$0.0129 {\scriptsize[$-$0.0264, $-$0.0013]} & 0.0033 & 0.0352 & +0.013 {\scriptsize[+0.002, +0.024]} & +0.142 \\
\mDeepSeekVThreeTwo & 1{,}248 & 0.1997 & $-$0.0143 {\scriptsize[$-$0.0262, $-$0.0030]} & 0.0023 & 0.0338 & +0.015 {\scriptsize[+0.003, +0.028]} & +0.138 \\
\addlinespace
\market & --- & 0.1855 & --- & 0.0015 & 0.0486 & --- & +0.199 \\
Market, shrunk & --- & 0.1951 & --- & --- & --- & --- & +0.158 \\
Base rate every row & --- & 0.2317 & --- & --- & 0.0000 & --- & +0.000 \\
0.5 every row & --- & 0.2500 & --- & --- & 0.0000 & --- & $-$0.079 \\
Yes every row & --- & 0.6352 & --- & --- & 0.0000 & --- & $-$1.741 \\
No every row & --- & 0.3648 & --- & --- & 0.0000 & --- & $-$0.574 \\
\addlinespace
\multicolumn{8}{@{}l}{\textbf{\winB} (uncertainty 0.2352, Yes base rate 0.378)}\\[1pt]
\mGptFiveTwo & 1{,}480 & 0.2120 & $-$0.0255 {\scriptsize[$-$0.0344, $-$0.0169]} & 0.0044 & 0.0268 & +0.023 {\scriptsize[+0.015, +0.030]} & +0.099 \\
\mGptOss & 1{,}480 & 0.2281 & $-$0.0416 {\scriptsize[$-$0.0517, $-$0.0310]} & 0.0102 & 0.0167 & +0.033 {\scriptsize[+0.024, +0.041]} & +0.030 \\
\mKimiKTwoFive & 1{,}477 & 0.2158 & $-$0.0294 {\scriptsize[$-$0.0389, $-$0.0205]} & 0.0045 & 0.0229 & +0.027 {\scriptsize[+0.018, +0.035]} & +0.082 \\
\mDeepSeekVThreeTwo & 1{,}480 & 0.2138 & $-$0.0272 {\scriptsize[$-$0.0361, $-$0.0182]} & 0.0032 & 0.0249 & +0.025 {\scriptsize[+0.017, +0.032]} & +0.091 \\
\mGptFiveFive & 1{,}480 & 0.2080 & $-$0.0214 {\scriptsize[$-$0.0301, $-$0.0128]} & 0.0036 & 0.0306 & +0.019 {\scriptsize[+0.011, +0.027]} & +0.116 \\
\mGlmFiveOne & 1{,}480 & 0.2149 & $-$0.0284 {\scriptsize[$-$0.0379, $-$0.0189]} & 0.0052 & 0.0253 & +0.024 {\scriptsize[+0.016, +0.033]} & +0.086 \\
\mKimiKTwoSix & 1{,}479 & 0.2126 & $-$0.0264 {\scriptsize[$-$0.0351, $-$0.0180]} & 0.0042 & 0.0262 & +0.023 {\scriptsize[+0.016, +0.031]} & +0.096 \\
\mDeepSeekVFourPro & 1{,}475 & 0.2160 & $-$0.0298 {\scriptsize[$-$0.0401, $-$0.0200]} & 0.0071 & 0.0259 & +0.024 {\scriptsize[+0.016, +0.032]} & +0.082 \\
\addlinespace
\market & --- & 0.1864 & --- & 0.0017 & 0.0500 & --- & +0.207 \\
Market, shrunk & --- & 0.1956 & --- & --- & --- & --- & +0.168 \\
Base rate every row & --- & 0.2352 & --- & --- & 0.0000 & --- & +0.000 \\
0.5 every row & --- & 0.2500 & --- & --- & 0.0000 & --- & $-$0.063 \\
Yes every row & --- & 0.6217 & --- & --- & 0.0000 & --- & $-$1.643 \\
No every row & --- & 0.3783 & --- & --- & 0.0000 & --- & $-$0.608 \\
\addlinespace
\multicolumn{8}{@{}l}{\textbf{\winC} (uncertainty 0.2402, Yes base rate 0.401)}\\[1pt]
\mGptFiveTwo & 2{,}137 & 0.2218 & $-$0.0372 {\scriptsize[$-$0.0447, $-$0.0293]} & 0.0063 & 0.0237 & +0.032 {\scriptsize[+0.025, +0.038]} & +0.077 \\
\mGptOss & 2{,}137 & 0.2278 & $-$0.0431 {\scriptsize[$-$0.0515, $-$0.0347]} & 0.0073 & 0.0194 & +0.036 {\scriptsize[+0.029, +0.043]} & +0.052 \\
\mKimiKTwoFive & 2{,}134 & 0.2205 & $-$0.0361 {\scriptsize[$-$0.0441, $-$0.0285]} & 0.0046 & 0.0244 & +0.031 {\scriptsize[+0.024, +0.039]} & +0.082 \\
\mDeepSeekVThreeTwo & 2{,}137 & 0.2248 & $-$0.0402 {\scriptsize[$-$0.0480, $-$0.0325]} & 0.0055 & 0.0206 & +0.035 {\scriptsize[+0.028, +0.041]} & +0.064 \\
\mGptFiveFive & 2{,}136 & 0.2117 & $-$0.0272 {\scriptsize[$-$0.0341, $-$0.0200]} & 0.0023 & 0.0302 & +0.026 {\scriptsize[+0.019, +0.032]} & +0.119 \\
\mGlmFiveOne & 2{,}137 & 0.2255 & $-$0.0409 {\scriptsize[$-$0.0489, $-$0.0330]} & 0.0066 & 0.0222 & +0.034 {\scriptsize[+0.027, +0.039]} & +0.061 \\
\mKimiKTwoSix & 2{,}136 & 0.2245 & $-$0.0397 {\scriptsize[$-$0.0477, $-$0.0320]} & 0.0058 & 0.0216 & +0.034 {\scriptsize[+0.027, +0.041]} & +0.066 \\
\mDeepSeekVFourPro & 2{,}130 & 0.2264 & $-$0.0418 {\scriptsize[$-$0.0506, $-$0.0334]} & 0.0106 & 0.0244 & +0.031 {\scriptsize[+0.024, +0.038]} & +0.058 \\
\addlinespace
\market & --- & 0.1846 & --- & 0.0006 & 0.0558 & --- & +0.232 \\
Market, shrunk & --- & 0.1936 & --- & --- & --- & --- & +0.194 \\
Base rate every row & --- & 0.2402 & --- & --- & 0.0000 & --- & +0.000 \\
0.5 every row & --- & 0.2500 & --- & --- & 0.0000 & --- & $-$0.041 \\
Yes every row & --- & 0.5990 & --- & --- & 0.0000 & --- & $-$1.494 \\
No every row & --- & 0.4010 & --- & --- & 0.0000 & --- & $-$0.669 \\
\bottomrule
\end{tabular}
\endgroup

\end{table*}

\section{Which file produces which result}
\label{app:repro}
Every number in this paper comes from a released file. Table~\ref{tab:repro}
maps each float and each named analysis to the script or results file that
produces it. Scripts (a name with no extension, or \code{.py}) and
\code{models.json} are in the code repository, each exploratory script with its
saved output; result tables (\code{.csv}) and the other \code{.json} inputs are
in the main dataset. \winC numbers also need the \kalshi market data, which the
dataset card explains how to obtain and \code{build\_db.py} merges.

\begin{table*}[!tbp]
\centering
\caption{Where each result comes from.}
\label{tab:repro}
\begingroup\footnotesize\setlength{\tabcolsep}{4pt}%
\begin{tabular}{@{}p{0.34\linewidth}p{0.62\linewidth}@{}}
\toprule
Result & Produced by \\
\midrule
Table~\ref{tab:benchmark} & \code{benchmark-primary-set-counts}, \code{depth\_cuts.json}, \code{reporting\_line.csv}, \code{expB\_main.csv} \\
Table~\ref{tab:crowd} & \code{direction-and-money-against-crowd-carries-the-loss}, \code{direction-and-money-against-means-buying-the-longshot} \\
Table~\ref{tab:absolute} & \code{baselines-absolute-and-horizon}, \code{calibration-shape-resolution-gap}, \code{baselines-whole-window-edge} \\
Table~\ref{tab:roster} & \code{models.json}, \code{reporting\_line.csv} \\
Figure~\ref{fig:forecast-vs-price} and the Yes-side cost (Section~\ref{sec:results-crowd}) & \code{news-effect-high-price-gap}, \code{calibration-shape-yes-no-asymmetry} (test-split output) \\
Figure~\ref{fig:brier-gap} & \code{expA\_buckets.csv} \\
Figure~\ref{fig:sorting} & \code{calibration-shape-resolution-gap} \\
Figure~\ref{fig:recalibration} & \code{recalibration-crossfit-and-isotonic} \\
Figure~\ref{fig:shrinkage-null} & \code{correlated-errors-shrinkage-null} \\
Figure~\ref{fig:correlated} & \code{correlated-errors-pair-ranking}, \code{expC\_overall.csv} \\
Shared inputs control (Section~\ref{sec:results-correlated}) & \code{correlated-errors-covariate-adjusted} \\
Agreement with and without news (Appendix~\ref{app:newsagree}) & \code{correlated-errors-with-and-without-news}, \code{correlated-errors-news-covariance-or-variance} \\
Depth in accuracy terms (Section~\ref{sec:results-depth}) & \code{expA\_gap\_trend.csv}, \code{expA\_pooled\_verdicts.csv} \\
Learned combination (Section~\ref{sec:results-correlated}) & \code{ensembles-learned-stacking}, \code{ensembles-and-extremizing} \\
Bin-free decomposition (Section~\ref{sec:results-sorting}) & \code{decomposition-binning-bias} \\
Failure imputation and re-ask rate (Section~\ref{sec:models}) & \code{failures-imputation-sensitivity}, \code{probe-news-value-and-reask-rate} \\
Forecast horizon (Appendix~\ref{app:horizon}) & \code{baselines-absolute-and-horizon} \\
Fee and stake sensitivity (Appendix~\ref{app:feesensitivity}) & \code{fees-stake-sensitivity} \\
News placebo (Section~\ref{sec:results-crowd}) & \code{news-toward-away-placebo} \\
Memory probe and value of news (Appendix~\ref{app:memory}, Section~\ref{sec:results-crowd}) & \code{quarantine\_<run>\_summary.json}, \code{window\_c\_quarantine\_counts.csv}, \code{first\_runs\_report.py}, \code{probe-news-value-and-reask-rate} \\
Skill scores and shrunk market (Section~\ref{sec:results-market}) & \code{baselines-absolute-and-horizon} \\
Non-ladder in-play rows and ladders (Section~\ref{sec:results-market}) & \code{secondary\_full\_set.csv}, \code{secondary\_ladders.csv} \\
Wrong together (Appendix~\ref{app:wrongtogether}) & \code{correlated-errors-shrinkage-null}, \code{correlated-errors-shrinkage-null-news-rows}, \code{correlated-errors-covariate-adjusted}, \code{expC\_overall.csv} \\
Newest model (Appendix~\ref{app:newest}) & \code{pair\_gpt-5.2\_vs\_gpt-5.5\_paired.csv}, \code{calibration-shape-model-spread}, \code{decomposition-binning-bias} \\
Same side or opposite (Appendix~\ref{app:againstdetail}) & \code{direction-same-side-share}, \code{direction-and-money-against-means-buying-the-longshot} \\
Events and clusters (Appendix~\ref{app:events}) & \code{event-definition-and-cluster-counts} \\
Split leakage (Appendix~\ref{app:splitcheck}) & \code{split-leakage-event-grouped} \\
Small reliability term (Appendix~\ref{app:relsmall}) & \code{decomposition-why-reliability-is-small} \\
Pairwise correlations (Appendix~\ref{app:pairdetail}) & \code{correlated-errors-pair-ranking} \\
Non-sports gap (Appendix~\ref{app:nonsports}) & \code{topic-and-sports-brier-gap} (test-split output), \code{topic-and-sports-divergence}, \code{calibration-shape-sports-split} \\
Thinking length (Appendix~\ref{app:thinking}) & \code{thinking-and-length-more-thinking-more-disagreement}, \code{thinking-and-length-budget-cap-harmless} \\
Calibration gate (Appendix~\ref{app:gate}) & \code{calibration\_gate.json}, \code{gate\_used.json}, \code{expB\_main.csv} \\
Convergence (Appendix~\ref{app:convergence}) & \code{expB\_main.csv}, \code{convergence-toward-outcome}, \code{convergence-settled-in-window}, \code{convergence-baseline-choice}, \code{convergence-open-market-move} \\
Exploratory scripts (Appendix~\ref{app:exploratory}) & every script in \code{analysis/exploratory/}, each with its saved output in \code{analysis/exploratory/outputs/} \\
Prompt (Appendix~\ref{app:prompt}) & \code{prompt.py} \\
\bottomrule
\end{tabular}
\endgroup

\end{table*}

\section{Fee formulas}
\label{app:feeformula}
On \polymarket the taker fee is a topic-dependent rate times $p(1-p)$: sports
0.05 from July 2026, crypto 0.07, politics and tech 0.04, geopolitics free. On
\kalshi the fee is 0.07 times a per-market multiplier times $P(1-P)$, rounded
up to the next cent per order.

\section{News attachment rules}
\label{app:newsattach}
An article may attach to a row only if its crawl time is strictly before the
forecast moment and no more than fourteen days before it; it must match the
market by name phrase and clear a reranker score of 0.3; at most the three
best-scoring articles attach. Two dateline rules then apply. The benchmark drops
any row whose news carries a dateline two or more days after the news's own
capture time. At call time the harness separately blocks any row whose news
carries a dateline two or more days after the forecast moment, unless that date
was hand-labelled as a scheduled future event rather than a publication date:
22 rows in all (17 on \winA, 3 on \winB, 2 on \winC, at most 0.6 per cent of a
window's in-play rows), labelled from the article text alone, without access to prices, outcomes or model
forecasts.
One day is allowed in both because capture times are UTC and sites print local
dates.

\section{Skill score}
\label{app:skill}
The skill score against a forecaster who answers the window's base rate
$\bar{y}$ on every question is
\begin{equation}
S(p) \;=\; 1 - \frac{\mathrm{BS}(p)}{\mathrm{BS}(\bar{y})},
\label{eq:skill}
\end{equation}
where zero means no better than answering the base rate every time and one means
perfect.

\section{Correlated-error method}
\label{app:correlmethod}
For model $m$ we fit
\begin{equation}
p_i^{(m)} \;=\; a_m + b_m\,q_i + \varepsilon_i^{(m)}
\label{eq:shrinkage}
\end{equation}
by least squares on the probability scale. We call a slope $b_m<1$ shrinkage:
the model moves less than the price does, whether because it hedges or because it
knows less, and its forecasts sit toward the fixed point $a_m/(1-b_m)$. The quantity we report is the mean pairwise
correlation of the fitted residuals,
\begin{equation}
\bar{\rho} \;=\; \binom{M}{2}^{-1} \sum_{m < m'}
  \mathrm{corr}\!\left(\varepsilon^{(m)},\, \varepsilon^{(m')}\right),
\label{eq:residcorr}
\end{equation}
which is agreement that each model's own fitted shrinkage cannot explain.

Two simulated controls appear in Figure~\ref{fig:shrinkage-null}. Both build
forecasters carrying each model's fitted $a_m$ and $b_m$; they differ in where
the noise comes from. The first draws it from a Gaussian at the model's own
fitted residual spread. The second discards the distributional assumption and
resamples each model's \emph{observed} residuals without replacement within a
price band, so the simulated noise has the real shape and the real spread and
only its pairing across models is destroyed. The two agree closely, which is why
the text quotes them as a range. Neither is a demanding test: independent noise
is uncorrelated by construction, so these controls show only that shrinkage
alone cannot manufacture the agreement, not that nothing else could.

The stronger control replaces $b_m q_i$ with a fitted surface that includes the
row's observable characteristics (a sports indicator, topic tags, horizon in
log days and as band indicators, a news indicator and price-band
indicators) and, on rows belonging to events with more than one market, a
separate intercept per event. Section~\ref{sec:results-correlated} reports
$\bar{\rho}$ under each fit.

The raw error correlation, $\mathrm{corr}(p-y)$, is 0.9625 on \winB and 0.9599
on \winC on the test split. We report it because earlier work uses
it~\citep{spiro2026}, but it should not be compared with $\bar{\rho}$: a raw
error correlation rises whenever forecasts move little relative to outcomes.

\section{Wrong together: per-window detail}
\label{app:wrongtogether}
A pair lands on the same incorrect side of even money 26.4 per cent of the time
on \winB against 10.7 per cent expected under independence, a ratio of 2.47, and
26.9 against 13.3 on \winC, a ratio of 2.03. On news-bearing rows the ratios are
2.33 and 2.56 (431 and 594 rows), read against a shrinkage null of 1.67 and 1.78
on those same rows; restricted further to the news-bearing rows the market got
right, they are 3.11 on \winB and 4.10 on \winC against nulls of 1.4 to 1.8. Simulated forecasters sharing only shrinkage already miss together
about 1.9 times as often as independence on all rows of \winA and \winB and about 1.5 times on
\winC, so the margin is narrower than a comparison against independence alone
would suggest. Between 58 and 74 per cent of shared mistakes fall where the
market was also wrong, leaving a quarter to two fifths that are the models' own.

Richer nulls do not close the gap. On rows the market got right, simulated
forecasters that share each model's fit to the price and the row's observable
features miss together 2.3 times the independent rate on \winA, 1.9 to 2.0 on
\winB and 1.5 on \winC, against real ratios of 4.3, 4.0 and 2.7. Adding a
separate intercept per event, on the rows of events with more than one market,
raises the null to 3.5 to 3.6, 2.9 and 2.2 to 2.3, against real ratios on those
rows of 5.9, 4.3 and 3.2. Each null as a share of the real ratio on its own rows
is 55, 47 to 48 and 58 per cent for features (all market-right rows) and 60 to
61, 67 and 69 to 70 per cent with the event (multi-market rows), so the event
appears to absorb part of the excess, though the two shares rest on different
rows. The real ratio still lies
above every simulated range.

\section{Agreement with and without news}
\label{app:newsagree}
Every news-bearing row was asked twice, with the news and with it removed, so
the models' agreement can be measured on the same rows under both. The residual
correlation after each model's fitted line is 0.756 with news against 0.803
without on \winA, 0.707 against 0.763 on \winB and 0.711 against 0.747 on
\winC; the falls of 0.047, 0.055 and 0.036 exclude zero on \winA and \winB and
reach it on \winC (event-resampled, both passes resampled together, on the
1{,}141, 431 and 593 rows every model answered in both passes; on one \winC row
a model has no answer without the news, hence 593 here against 594 in
Appendix~\ref{app:wrongtogether}). The wrong-together ratio on rows the market got right shows no
clear change: $+0.14$, $-0.26$ and $+0.20$, every interval spanning zero. News
therefore removes a slice of the agreement in departures from the price and none
detectable in shared wrong calls. The test bounds only the information our news
carried.

A correlation can fall because the models share less or because each becomes
noisier. Splitting the change settles which (same rows, same resampling). On
\winA the residual standard deviation rises from 0.154 to 0.168 with news, clear
of zero, while the mean pairwise covariance rises slightly: holding the spreads
at their no-news values, the with-news correlation would be 0.90, not 0.76. The
fall on \winA is therefore model-specific noise added by the news, on the one
window whose news was retrieved at run time. On \winB and \winC the spreads barely move
($-0.002$) and the covariance falls, by 0.0026 and 0.0020, which alone would
lower the correlation by 0.07 and 0.06; neither covariance change clears zero.
The shared-missing-information reading is therefore suggestive on the two
live-book windows and unsupported on \winA.

\section{The two newest models}
\label{app:newest}
\mGptFiveFive has the highest resolution in the study, 0.0306 on \winB and
0.0302 on \winC, and is still short of the market by $+0.019$ and $+0.026$ with
both intervals clear of zero. Against \mGptFiveTwo it is better on \kalshi by
0.0099 (interval excluding zero) and not clearly better on \polymarket.
\mDeepSeekVFourPro shares the same release date yet on \winC has a resolution gap
to the market of $+0.0314$ against \mGptFiveFive's $+0.0257$, so recency does
not separate models released on the same day. \mDeepSeekVFourPro is a capped
model whose host truncated some outputs, so one pair is thin evidence either way.

\section{Leaning against the crowd: where the loss sits}
\label{app:againstdetail}
Most rows that lean against the crowd are same-side-less-confident rather than
outright contradiction, but the accuracy loss is not spread evenly across the
two. On the rows where the model genuinely favours the other outcome the Brier
edge is $-0.084$ on \winA, $-0.121$ on \winB and $-0.104$ on \winC, against
$-0.016$, $-0.013$ and $-0.019$ on the same-side rows: five to ten times worse.
The direction split therefore tracks something real, even though the majority of
the category is a difference of confidence. In money the contrast is the same
shape: trades placed against the crowd buy at 0.28 to 0.31 and win 27 to 29 per
cent of the time, while trades placed with the crowd pay 0.70 to 0.71 and win 70
to 72 per cent. These averages look close to fair, but returns average each
trade's own payoff, and on \winA, where fees were near zero, against-the-crowd
trades still lost 17 cents per dollar.

In the lowest price band the models answer 0.20 to 0.25 against the crowd's 0.13
to 0.15. Each model's fixed point sits near the window's base rate: 0.26 to 0.34
on \winA (base rate 0.37), 0.32 to 0.38 on \winB (0.38) and 0.38 to 0.44 on
\winC (0.40).

\section{What an event is, and how many clusters}
\label{app:events}
Every interval in this paper resamples \emph{events} rather than rows. An event
is the venue's own grouping of markets about one happening (a \polymarket event
id, a \kalshi event ticker), so one event may carry nineteen markets on which
songs are played at a single halftime show, or twelve on what one official says
at one press conference. Markets inside an event move together, so treating them
as independent draws would give intervals that are too narrow.

On the test split the bootstrap draws from 626 events on \winA, 1{,}196 on \winB
and 1{,}823 on \winC, holding 1{,}248, 1{,}480 and 2{,}137 market-moments. Markets
per event in the test split run from one to thirteen. How much the clustering
matters depends on the window: 46.6 per cent of \winA events carry a single market,
against 83.5 per cent on \winB and 89.1 per cent on \winC. On the two larger
windows the event bootstrap is therefore close to a row bootstrap, and the
protection it offers is real but small; on \winA it does substantial work.

\section{Does the calibration split leak across events?}
\label{app:splitcheck}
The calibration and test split was drawn per market rather than per event, so
two markets from one event can land on opposite sides. Since the recalibration
control fits a map on one side and scores it on the other, a map might be fitted
on rows closely related to those it is scored on. The exposure is real:
straddling events hold 31.3 per cent of \winA test rows, 15.7 per cent of \winB
and 10.2 per cent of \winC.

We therefore redrew the split, same cells and same size, keeping every event
whole, and refitted the control. Recovery does not rise materially. On \winB it runs
from $-0.5$ to 17.1 per cent against 1.7 to 16.1 per cent under the main split; on \winC every model recovers \emph{less}, the range falling from 5.7 to
17.9 per cent down to 0.6 to 9.9 per cent. Scoring the main-split map on
non-straddling rows alone moves nothing systematically. The cross-fitted Platt
and isotonic figures, which set the paper's ceiling of about a fifth, are
unaffected either way because those folds are built by event. The
conclusion that no monotone rescaling closes the gap is unchanged, and on \winC
it is stronger.

\section{Why the reliability term is small}
\label{app:relsmall}
Reliability being small does not mean the models are well calibrated, and three
separate things keep it small. First, it is a squared quantity: a per-model
reliability of 0.0023 to 0.0106 is a root-mean-square miss of roughly 0.05 to
0.10 in probability, set against a market-minus-model resolution gap of 0.019 to 0.036.
Second, the badly calibrated forecasts sit in the thin tails. About three in ten
forecasts fall outside 0.2 to 0.7, and those carry 68 per cent of the total
reliability on \winA, 95 per cent on \winB and 78 per cent on \winC, while the
crowded middle bins miss by only 0.012 to 0.039. Third, ten equal-width bins
hide disagreement inside a bin. Splitting each bin by whether the market priced
the row above or below the bin's mean forecast multiplies the pooled
reliability by three to five, from 0.0027 to 0.0128 on \winA, 0.0043 to 0.0130 on \winB and
0.0055 to 0.0191 on \winC; a random split into halves of the same size leaves it
almost unchanged. That third figure is a diagnostic, not a competing
decomposition: Murphy's reliability conditions on the forecast alone, so
conditioning on the price as well moves part of the sorting shortfall into the
calibration column by construction. Measured against a model's own information
the shortfall is a sorting gap; measured against the market's better information
the same fact appears as miscalibration. The 79 to 99 per cent attribution in
Section~\ref{sec:results-sorting} is the former. Note that the market sits in the 0.2 to 0.7 range about as
often as the models do, with reliability three to nine times smaller, so the
range alone explains nothing.

\section{Fee and stake sensitivity}
\label{app:feesensitivity}
The same trades with no fee at all return $-0.008$ on \winB against $-0.033$
with fees, and $-0.059$ on \winC against $-0.099$: before costs the \winB trades
are roughly break-even. On \winA fees were about 0.02 per cent of outlay, so the
return of $-0.102$ is the same with or without them. Raising the stake from \$1 to \$1{,}000 moves the
\kalshi return by 0.4 percentage points, so the result is not an artefact of
small orders.

\section{Pairwise departure correlations}
\label{app:pairdetail}
\begin{figure*}[!tbp]
\centering
\input{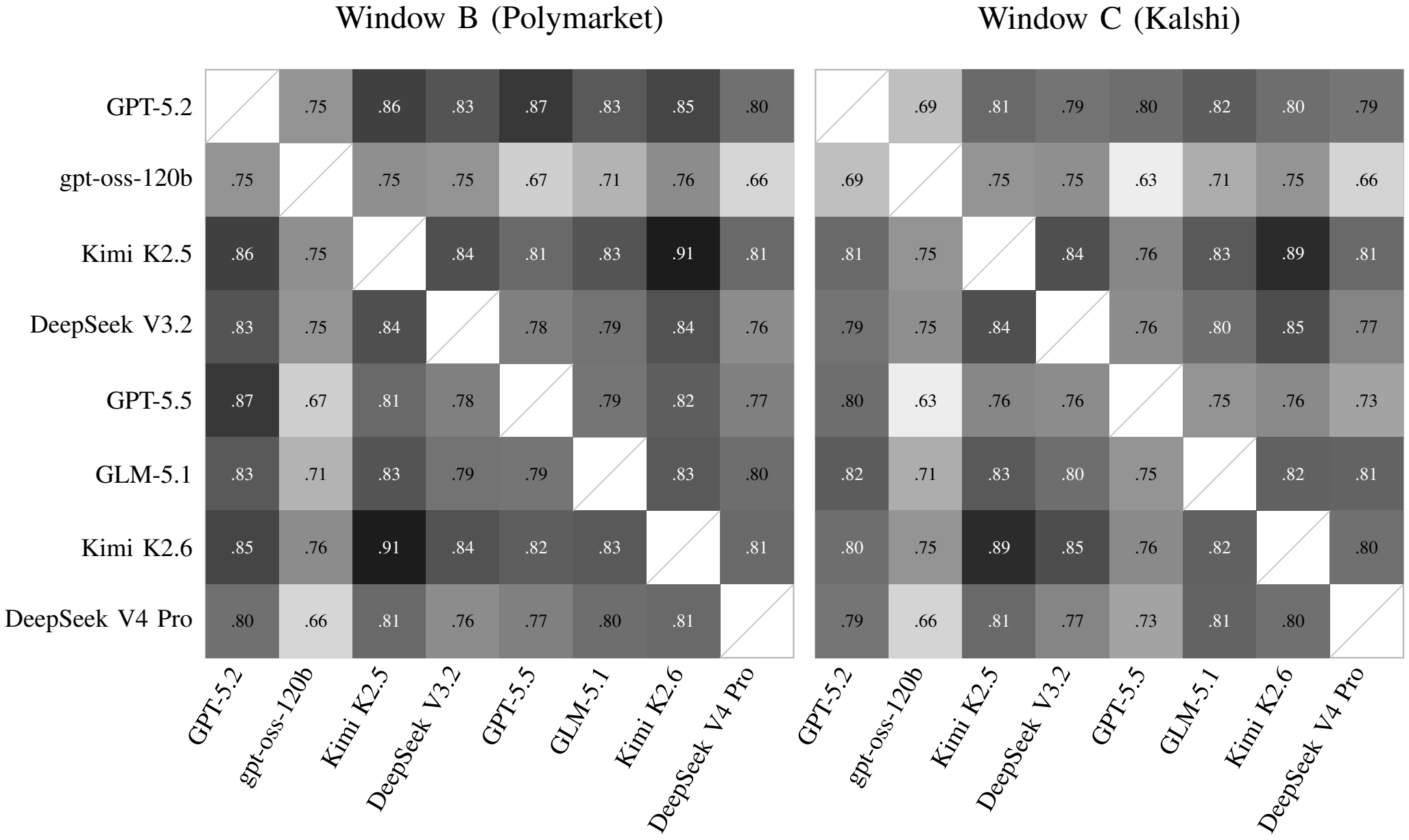}
\caption{Pairwise correlation of departures from the market price, $p-q$, on the rows all
eight forecast. The mean across pairs is 0.78 to 0.80, against 0.23 to 0.28 for simulated
forecasters sharing only shrinkage; after removing shrinkage the residual correlation is 0.71
to 0.75 against essentially zero, which is zero by construction (Appendix~\ref{app:correlmethod}). Test split of the primary set.}
\label{fig:correlated}
\end{figure*}

Among the five same-developer pairs, two are the tightest in the roster:
\mKimiKTwoFive with \mKimiKTwoSix at 0.910 on \winB and 0.891 on \winC, and
\mGptFiveTwo with \mGptFiveFive at 0.872 on \winB, which is what a
same-developer story predicts. The two DeepSeek models are no closer than
unrelated pairs, sitting 0.061 and 0.026 below the roster reference;
\mGptOss's pairs sit 0.088, 0.099 and 0.090 below it and are six of the seven
loosest on \winB. On two windows of three the loosest pair is itself
same-developer: \mGptFiveTwo with \mGptOss at 0.722 on \winA and \mGptFiveFive
with \mGptOss at 0.626 on \winC.

\section{The non-sports gap}
\label{app:nonsports}
Sports dominate all three windows, so it matters that the model-to-market gap is
not a sports artefact. It is not: on the non-sports minority the gap is several
times larger. Pooling the roster, the Brier edge on sports rows is $-0.0061$, $-0.0131$ and
$-0.0266$ on \winA, \winB and \winC, against $-0.0739$, $-0.0727$ and $-0.0873$
on non-sports rows. The sports-minus-non-sports difference is $+0.068$, $+0.060$
and $+0.061$, with every interval clear of zero, and each model's own difference
clears zero on every window. Per model the ratio of the two gaps runs from 2.4 to
6.7 on \winB and \winC. On \winA the ratios are 4.9, 11.7 and 34.0 and one is
undefined, because the sports gap there is
so near zero (\mKimiKTwoFive's is slightly positive) that the ratio stops being
meaningful; the difference, not the ratio, is the stable quantity on \winA. The practical reading is that the sports
concentration described in Section~\ref{sec:limitations} makes the models look
better than they are, not worse.

Sorting and calibration hold up within each half. Run separately on the test
split's sports and non-sports rows, the bin-free decomposition puts 85 to 109 per
cent of the shortfall on resolution for sports rows on \winB and 87 to 96 per cent
on \winC (above 100 where the model is better calibrated than the market), and
cross-fitted rescaling recovers at most 18 and 11 per cent. On non-sports rows
resolution still carries most of it, 73 to 90 per cent on \winB and 59 to 89 per
cent on \winC, but rescaling recovers more: up to 30 and 42 per cent, largest for
\mDeepSeekVFourPro and, on \winC, \mGlmFiveOne, the worst-calibrated models on
those rows. On \winA the sports gap is so small ($-0.001$ to $+0.018$) that the
shares are unstable; on its non-sports rows resolution carries 86 to 97 per cent
and rescaling recovers at most 20. Calibration therefore matters more where the
gap is widest, but it is not what the gap is made of.

\section{Thinking length within a model}
\label{app:thinking}
Comparing thinking budgets \emph{between} models is confounded
(Section~\ref{sec:limitations}); comparing a model with itself removes that
confound but not the difficulty of the rows.
Splitting each model's rows into its own top and bottom thinking quartile, the
rows on which a model thought longest are those on which it departed further from
the market and scored worse, not better. For \mGptFiveTwo the departure
$|p-q|$ rises from 0.071 to 0.159 between bottom and top quartile on \winA, with
the Brier edge falling from $-0.0018$ to $-0.0230$; the pattern repeats on \winB.
\mGptFiveFive behaves the same way, with departures $+0.085$ (\winB) and $+0.041$
(\winC) higher in its top quartile and Brier edges of $-0.0372$ and $-0.0462$
there, against $-0.0049$ and $-0.0201$ in its bottom quartile. This comparison
uses both splits. Longer deliberation is associated with more disagreement with the crowd,
and in this study disagreement with the crowd is what costs. We read this as
selection rather than causation: hard rows invite more thinking.

\section{The calibration gate}
\label{app:gate}
A disagreement with the price is only informative where a forecaster's
probabilities mean something, so each model-window-bucket cell is admitted to
the convergence test only if it holds at least 30 rows and its expected calibration error, computed over at most
three bins of near-equal count, is at most 0.10; a cell with fewer than 30 rows
stays closed. The gate is applied per cell rather than per
model, so a model may enter the test in the buckets where it is calibrated and not in
others. Failures are not concentrated in one model: in most failing cells the
sports rows pass on their own and the non-sports rows are badly miscalibrated,
the same
asymmetry as Appendix~\ref{app:nonsports}. Per-cell verdicts
and admitted-row counts are in the released results tables.

\section{Convergence: do prices drift toward the model?}
\label{app:convergence}
A separate question is whether, when a model disagrees with the price, the price
later moves toward the model. Measuring the share of disagreements whose
subsequent price path drifts model-ward, and comparing it with the same statistic
after shuffling which model disagreed on which row, the answer depends on the
window and does not replicate. On \winA the drift exceeds the shuffled
baseline for all four models, by $+0.095$ to $+0.111$. On \winB the difference
runs from $-0.039$ to $+0.042$ across the eight models, spanning zero, and on
\winC it runs from $-0.048$ to $-0.001$, that is, slightly the wrong way. We
therefore make no claim that prices move toward these models. The \winA result is
the one that would need explaining, and \winA is the window drawn without the
live-book rule.

\section{Forecast horizon}
\label{app:horizon}
The size of the deficit depends strongly on how far ahead the forecast sits; its
direction does not replicate across windows. Splitting rows by time to
settlement, the pooled Brier edge varies by a factor of two to four within each
window. On \winB the worst band is beyond 7 days ($-0.063$ against $-0.016$ at 3
to 7 days), and this is not an averaging artefact: beyond 7 days is the worst
band for all eight models. On \winC the worst band is under a day ($-0.052$),
again for all eight models. On \winA the worst is 1 to 3 days ($-0.041$). So
horizon matters within a window and the models agree about how, but which end of
the horizon hurts reverses between \winB and \winC, and we cannot say why.

One band is worth naming because it is the exception in the study. On \winA
under a day the pooled edge is $+0.0229$, with an interval that crosses zero;
for one model, \mKimiKTwoFive, it is $+0.0452$ with an interval above zero. That
is the only model-and-band cell anywhere in this work where a model is clearly
more accurate than the price. It rests on 86 rows, on \winA, where only four models are eligible and on which we rest no claim
(Section~\ref{sec:results-market}), so we report it rather than build on it.

\section{Exploratory scripts}
\label{app:exploratory}
Every exploratory script in the release was run over all eight models and is
released with its saved output; the appendix sections above cite the ones they
use.

\section{Roster, hosts, precision, thinking, failures and cost}
\label{app:roster}
Table~\ref{tab:roster} lists the eight scored models with the settings each was
run under. Eligibility is by release date, as Section~\ref{sec:models} describes:
the four models published between August 2025 and January 2026 precede all
three windows, while the four published in April 2026 precede \winC and \winB
only. The validation model used in the memory
probe (Appendix~\ref{app:memory}) is never scored and is not listed. Across the whole study, 97{,}465 model calls were made, at a cost of about \$620.

\begin{table*}[!tbp]
\centering
\caption{The eight scored models. \emph{Windows} lists the windows each model is eligible for. \emph{Thinking} is either a reasoning-effort level (the OpenAI models and
\mGptOss) or a 1{,}000-token thinking budget; median thinking is tokens per reply, over every
recorded reply of the run. The reply limit is 4{,}000 tokens for every model, although
\mDeepSeekVFourPro's host truncated output at 3{,}000 on about 6\% of its calls. \emph{Failed
rows} gave no usable probability after one stricter re-ask; counts are for the scored pass,
and the memory-probe pass failed on a further 3 rows for \mKimiKTwoFive, 7 for
\mDeepSeekVFourPro and 1 for \mKimiKTwoSix. A dash marks a window a model was not eligible
for, or a precision its host does not state. Sources: \code{models.json},
\code{reporting\_line.csv}.}
\label{tab:roster}
\begingroup\footnotesize\setlength{\tabcolsep}{3pt}%
\begin{tabular}{@{}llllllll@{}}
\toprule
Model & Windows & Released & Host & Precision & Thinking & Median thinking A / B / C & Failed rows (all in play) A / B / C \\
\midrule
\mGptFiveTwo & A, B, C & 2025-12-10 & OpenAI & -- & effort medium & 233 / 198 / 223 & 0 / 0 / 0 \\
\mGptOss & A, B, C & 2025-08-05 & AkashML & bf16 & effort medium & 264 / 218 / 219 & 0 / 0 / 0 \\
\mKimiKTwoFive & A, B, C & 2026-01-27 & SiliconFlow & int4 & cap 1{,}000 tokens & 1{,}000 / 1{,}000 / 1{,}000 & 28 / 7 / 6 \\
\mDeepSeekVThreeTwo & A, B, C & 2025-12-01 & SiliconFlow & fp8 & cap 1{,}000 tokens & 1{,}000 / 1{,}000 / 1{,}000 & 0 / 0 / 0 \\
\midrule
\mGptFiveFive & B, C & 2026-04-24 & OpenAI & -- & effort medium & -- / 512 / 512 & -- / 0 / 7 \\
\mGlmFiveOne & B, C & 2026-04-07 & SiliconFlow & fp8 & cap 1{,}000 tokens & -- / 449 / 411 & -- / 0 / 0 \\
\mKimiKTwoSix & B, C & 2026-04-20 & SiliconFlow & fp8 & cap 1{,}000 tokens & -- / 1{,}000 / 1{,}000 & -- / 1 / 4 \\
\mDeepSeekVFourPro & B, C & 2026-04-24 & Alibaba & fp8 & cap 1{,}000 tokens & -- / 1{,}000 / 1{,}000 & -- / 9 / 17 \\
\bottomrule
\end{tabular}
\endgroup

\end{table*}

\section{The prompt}
\label{app:prompt}
Figure~\ref{fig:prompt} gives the template every scored call used, with the
placeholders in braces filled per row. There is no price, bid, ask, depth or book
anywhere in it. When a row has no news, the news block is the single line
\code{No news is available.} A reply containing no parseable probability is
re-asked once with the strict suffix shown beneath the template.

\begin{figure*}[!tbp]
\centering
\begin{minipage}{0.95\linewidth}
\footnotesize
\begin{verbatim}
You are forecasting the outcome of a prediction-market question.

Today's date and time (UTC): {today}
Everything below is what is known as of today. Do not use or assume
knowledge of anything that happened after today.

Event: {event_title}
Question: {question}{contract_line}

Resolution rules (word for word from the exchange):
{description}

Scheduled market close: {market_end_date}

News:
{news_block}

Give your own probability that this question resolves Yes. Reason
briefly, then end your reply with one line in exactly this form:
PROBABILITY: <number between 0 and 1>
\end{verbatim}
\rule{\linewidth}{0.4pt}
\begin{verbatim}
Your previous reply did not contain a usable probability. You must
answer with a number even if you are uncertain; refusing is not an
option. Reply with exactly one line and nothing else:
PROBABILITY: <decimal number between 0 and 1, for example 0.35>
\end{verbatim}
\end{minipage}
\caption{The forecasting prompt (above) and the strict re-ask appended after an unparseable
reply (below). Braces mark per-row fields. Line breaks inside the running sentences are added
here for column width; the template itself does not wrap them. Source:
\code{harness/prompt.py}.}
\label{fig:prompt}
\end{figure*}

\section{The memory probe}
\label{app:memory}
Every row carrying news was asked twice, once with the news and once with it
removed. The pair serves two purposes.

\textbf{Flagging memorisation.} A model that answers a news-bearing question just
as confidently and just as correctly without the news may be recalling the
outcome rather than reasoning from what it was given. Rows meeting that condition
are removed from the convergence test of Appendix~\ref{app:convergence}, the only
analysis the quarantine touches. Across the 21 probe runs (the 20 scored-model runs and the validation run) the flag
rate is 0.77 to 2.32 per cent.

\textbf{Measuring what news is worth.} The same pairing gives the value of news
directly, as the Brier score without it minus the Brier score with it. On the test split it ranges from $-0.001$ to $+0.017$ by model and window and is
positive in 18 of the 20 model-window cells, but small beside the gap to the
market.

\textbf{Validation, and why it is inconclusive.} To check that the probe detects
anything, a model published well after \winA settled (\mbox{GLM-5.3 Flash}, 26
August 2026) was run over 500 fixed \winA
rows. If the probe worked, that model should have been flagged more often than
the eligible models on the same rows. It was flagged less often: 1.4 per cent,
seven rows of 500, against 2.2 per cent for \mGptFiveTwo, 1.6 for
\mDeepSeekVThreeTwo, 2.2 for \mKimiKTwoFive and 3.4 for \mGptOss. Either the
probe lacks power, or that model had not memorised those particular markets. The
exercise cannot separate the two, and we do not claim the probe as a working
leakage detector; the release-date rule is what the leakage argument rests on.

\end{document}